\documentclass[aps,pra,amsfonts,floatfix,superscriptaddress,longbibliography,twocolumn,footinbib]{revtex4-2}

\usepackage[utf8]{inputenc}
\usepackage{amsmath}    
\usepackage{amssymb}
\usepackage{mathbbol}
\usepackage{graphicx}   
\usepackage{verbatim}   
\usepackage{subfigure}  
\usepackage{hyperref} 
\usepackage{scalerel}
\usepackage{cancel}
\usepackage{soul}
\usepackage[normalem]{ulem}
\usepackage[dvipsnames]{xcolor}
\usepackage{siunitx}
\usepackage{physics}
\usepackage{enumerate} 
\usepackage{empheq}

\usepackage{orcidlink}

\newcommand{\ac}{\ensuremath{\hat{a}}}
\newcommand{\ad}{\ensuremath{\hat{a}^{\dagger}}}
 
\begin{document}
\title{Controlled chiral state transfer in a three-photon Kerr parametric oscillator}

\author{Bidhi Vijaywargia\,\orcidlink{0009-0009-0491-3513}}
\affiliation{Department of Physics, University of Connecticut, Storrs, Connecticut 06269, USA}

\author{Victor S. Batista\,
\orcidlink{0000-0002-3262-1237}}
\affiliation{Department of Chemistry, Yale University, New Haven, Connecticut 06520, United States}
\affiliation{Yale Quantum Institute, Yale University, New Haven, Connecticut 06511, United States}

\author{Lea F. Santos\,\orcidlink{0000-0001-9400-2709}}  
\affiliation{Department of Physics, University of Connecticut, Storrs, Connecticut 06269, USA}

\begin{abstract}
Chiral state transfer has been investigated in networks of coupled systems. Here, we demonstrate controllable chiral state transfer among the three phase-space wells of a single three-photon Kerr parametric oscillator, a system realized in superconducting circuits. The threefold symmetry of the oscillator gives rise to energy-level triplets. We identify a simple relation between the frequency and amplitude of the three-photon drive that determines when the levels within each triplet become equally spaced. At these points, a state initially localized in one well undergoes perfect clockwise or counterclockwise circulation among the three wells. This cyclic evolution implements a qutrit X-gate or its inverse, depending on the direction of circulation. We also show that consecutive triplets exhibit opposite chiralities and investigate the robustness of chiral transfer against single-photon loss and higher-order driving corrections. Building on recent experimental advances, we propose a protocol to observe chiral circulation through localized-state preparation and tomography.
\end{abstract}

\maketitle

\section{Introduction}

Coherent quantum-state transfer between components of a quantum device is important for quantum information processing. A central challenge is to control the dynamics so that a quantum state reaches a desired destination rather than spreading throughout the system~\cite{bose2003spinchain,christandl2004pst}. Chiral quantum walks offer a way to achieve directional transport by exploiting the phases of complex hopping amplitudes to control quantum interference~\cite{zimboras2013chiral,lu2016chiral}. These phases play the role of synthetic gauge potentials, analogous to the magnetic vector potential for charged particles. When accumulated around closed paths, the phases give rise to an effective magnetic flux that can 
favor propagation in a chosen direction. Related manifestations of phase-controlled transport have been observed experimentally in ultracold atomic systems~\cite{Atala2014,An2017} and photonic lattices~\cite{Hafezi2013}. Chiral quantum-state transfer has also been investigated theoretically in networks with arbitrary numbers of nodes, allowing quantum routing between any pair of nodes~\cite{feng2025routing}.

A three-site ring provides the simplest setting for investigating chiral circulation, where an excitation propagates preferentially clockwise or counterclockwise. For uniform hopping strengths, perfect circulation occurs when the hopping phases yield three equally spaced energy levels~\cite{koch2010timereversal,liu2015quantum}. These dynamics have inspired proposals for quantum routing with Rydberg atoms~\cite{palaiodimopoulos2024chiral} and have been extended to rings of arbitrary size~\cite{guo2026chiral}. Experimentally, chiral photon transport has been demonstrated in a ring of three coupled superconducting qubits~\cite{Roushan2017}. Phase-dependent interference has also been exploited to achieve nonreciprocal microwave transport in superconducting 
three-port circulators~\cite{sliwa2015circulator,Navarathna2023}. In addition, chiral energy circulation has been realized in a classical system of three mechanical oscillators coupled through externally controlled feedback forces~\cite{Velkovsky2024}, where nonlinear interactions can stabilize chiral solitary waves. 

Here, we investigate a different realization of chiral state transfer involving a single nonlinear oscillator rather than a network of coupled systems. Our system is a three-photon Kerr parametric oscillator (3KPO), a driven oscillator exhibiting period tripling. For appropriately chosen parameters, its classical phase space contains three equivalent wells related by threefold rotational symmetry, which play the role of the three sites of a ring. The three wells give rise to energy-level triplets, with splittings determined by the tunneling amplitudes.  Unlike the quantum walks in oscillator phase space implemented with an auxiliary two-level system~\cite{xue2008quantum,schmitz2009quantum,flurin2017observing}, state transfer in the 3KPO results from tunneling between the wells.

The interplay between symmetry, quantum tunneling, and spectral degeneracies has been extensively investigated in Kerr parametric oscillators (KPOs) with different driving orders~\cite{marthaler2007interference,Goto2016,puri2017engineering,kwon2022autonomous,chavezcarlos2023kissing,pradoreynoso2023tunneling,iachello2023symmetries,ruiz2023twophoton,frattini2024pairwise,venkatraman2024degeneracies,pradoreynoso2025phase}. Of particular relevance to our work are theoretical studies showing that tunneling between symmetry-related phase-space wells can acquire geometric phases that affect the energy splittings and lead to spectral crossings in period-tripling oscillators~\cite{guo2013phasespace,guo2016synthesizing,zhang2017timetranslation,lorch2019periodtripling}. The spectral degeneracies of the 3KPO are of interest for quantum information processing for their potential use in protected qutrit encoding~\cite{bruno2026threephoton}. Alongside these theoretical developments, superconducting circuits have emerged as a platform for exploring period-tripling dynamics~\cite{arndt2022prl}. Following the observation of period tripling in the classical regime~\cite{svensson2017periodtripling}, a recent experiment realized a 3KPO in the coherent quantum regime, demonstrating three-photon Rabi oscillations and three-component cat states characterized by Wigner-function tomography~\cite{kwon2026catqutrit}.

Despite these advances, the possibility of exploiting the spectral structure of a single 3KPO to control chiral state transfer remains largely unexplored. In this work, we show that equally spaced energy levels within a triplet enable the perfect clockwise or counterclockwise circulation of a quantum state initially localized in one of the three phase-space wells.  By factorizing the quantum Hamiltonian, we identify a simple relation between the frequency and amplitude of the three-photon drive to control the spectral structure. We further determine how the phase accumulated along the loop depends on the drive parameters and the triplet index. This dependence allows us to reverse the direction of circulation either by tuning the drive parameters within a given triplet or by selecting consecutive triplets at nearly the same Hamiltonian parameters.
The resulting chiral circulation implements a logical X-gate, or its inverse, on a qutrit encoded in the three localized states.

\begin{figure*}[t]
\centering
\includegraphics[width= 0.96\textwidth]{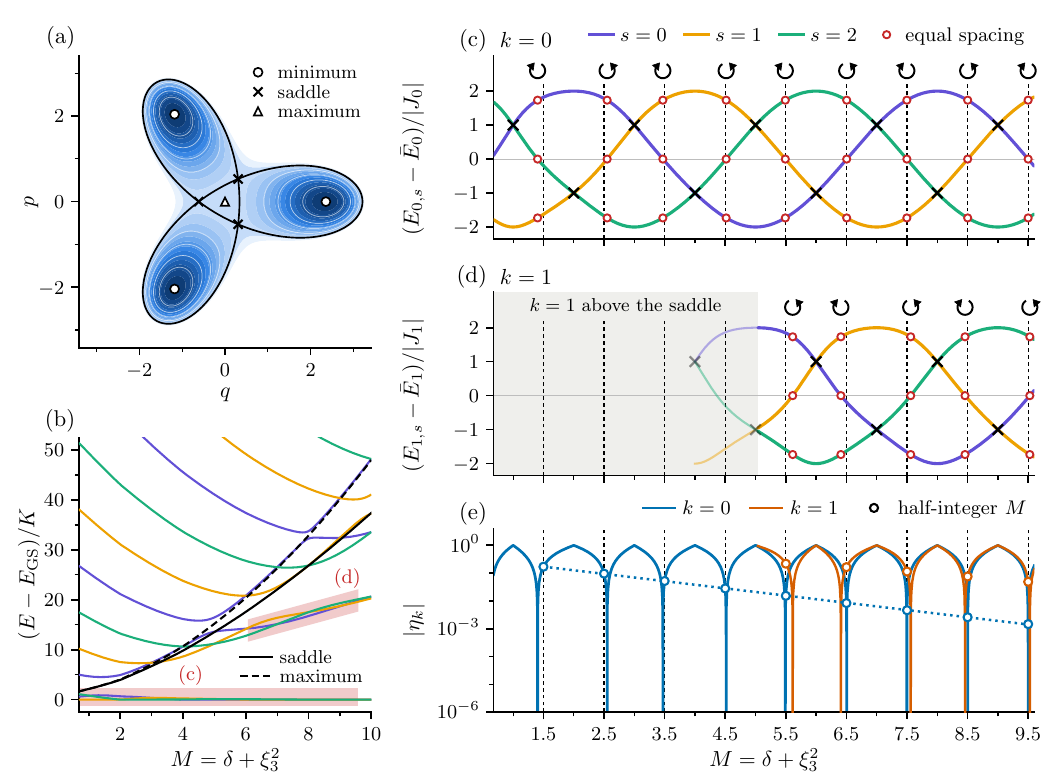}
\caption{(a) Classical phase-space structure of the three-photon Kerr parametric oscillator for $\xi_3 = 0.822$ and $\delta =1.44$. The three equivalent global minima (circles), three saddle points (crosses), and the local maximum (triangle) at the origin are indicated. The black curve is the separatrix at the saddle-point energy. 
(b) Energy levels measured relative to the ground-state energy $E_{\text{GS}}$ and in units of $K$ as functions of $M=\delta + \xi_3^2$, with different colors identifying the three symmetry sectors. The black solid (dashed) line indicates the energy of the saddle points (local maximum). Below the saddle-point energy, the levels organize into nearly degenerate triplets, whose splittings at large $M$ are not resolved at this scale. The shaded regions highlight the triplets shown in (c) and (d).
(c) Energies of the three states forming the lowest-energy triplet ($k=0$) as functions of $M$.  
(d) Same as (c), but for the first excited triplet ($k=1$). The shaded region indicates values of $M$ for which at least one level of the $k=1$ triplet lies above the saddle-point energy and is not associated with states localized in the three wells. 
In (c) and (d), the energies are measured relative to their mean value $\bar E_k$ and in units of $|J_k|$, as given by Eq.~(\ref{eq:Hring}). 
Level crossings (crosses) between different symmetry sectors occur at integer values of $M$, and equally spaced levels (circles) occur near half-integer values of $M$ (vertical dashed lines). 
The arrows indicate the direction of circulation, which is opposite for the two triplets near the same half-integer values of $M$. 
(e) Absolute deviation from equal energy spacing, $|\eta_k|$, as a function of $M$ for the $k=0$ (blue) and $k=1$ (orange) triplets. The solid curves exhibit sharp minima near half-integer values of $M$, indicated by vertical dashed lines. Open circles show $|\eta_k|$ evaluated at exactly half-integer values of $M$ and the dotted line is an exponential fit for this range of values of $M$. In (b)-(e): $\xi_3 = 0.822$, as in the experimental realization of the 3KPO~\cite{kwon2026catqutrit}, and we vary $\delta$.
}
\label{fig:ClassicalRegions}
\end{figure*}

We also derive the conditions  for perfect cyclic transfer when the three levels of a triplet are not equally spaced. Equal spacing, however, minimizes the transfer time for a fixed tunneling strength. 

In addition, we extend our analysis to include experimentally relevant effects, such as dissipation and corrections to the Hamiltonian. Previous studies of dissipative period-tripling oscillators have investigated quantum activation and its competition with coherent tunneling~\cite{zhang2019nonlocal,gosner2020periodtripling}. Here, we examine the robustness of chiral state transfer against single-photon loss and obtain an approximate expression for the transfer fidelity in terms of the photon-loss rate, mean photon number, and transfer time. We further investigate the effects of the higher-order driving correction identified in the 3KPO experiment in Ref.~\cite{kwon2026catqutrit} and show that directional transfer can be recovered by retuning the Hamiltonian parameters.

Based on these results and the experimental capabilities demonstrated in Ref.~\cite{kwon2026catqutrit}, we propose a protocol to observe chiral quantum-state transfer in a single oscillator. The protocol combines preparation of a state localized in one phase-space well with time-resolved Wigner-function tomography~\cite{iyama2024interference} to track its clockwise or counterclockwise circulation. 

This paper is organized as follows. In Sec.~\ref{sec:model}, we introduce the 3KPO Hamiltonian and identify the spectral conditions for equally spaced energy levels within each triplet. In Sec.~\ref{sec:chiral_circulation}, we construct the effective three-site ring Hamiltonian and establish the connection between the energy spectrum, the loop phase, and the direction of chiral circulation. We also derive the conditions for perfect state transfer beyond equally spaced levels and discuss the implementation of a qutrit 
X-gate. In Sec.~\ref{sec:experimental_conditions}, we investigate the robustness of chiral circulation against single-photon loss, higher-order driving corrections, and imperfect initial-state preparation. We derive an 
analytical expression for the transfer fidelity, and propose a protocol for the experimental observation of chiral circulation. Our conclusions and perspectives are presented in Sec.~\ref{sec:conclusion}.

\section{Model and energy spectrum}
\label{sec:model}

The 3KPO is a Kerr nonlinear oscillator with bare frequency $\omega_K$ driven at $\omega_d \approx 3\omega_K$ with amplitude $\epsilon_3$. Within the rotating-wave approximation, its effective time-independent Hamiltonian in a frame rotating at $\omega_d/3$ is
\begin{equation}
\label{eq:hamil_3kpo}
\frac{\hat H}{K} = -\delta\hat a^\dagger\hat a +\hat a^{\dagger 2}\hat a^2 -\xi_3\left(\hat a^{\dagger 3}+\hat a^3\right),
\end{equation}
where $\hat a^\dagger$ ($\hat a$) is the bosonic creation (annihilation) operator. We set $\hbar=1$ and measure energies in units of the Kerr nonlinear coefficient $K$. The dimensionless parameters $\delta=(\omega_K-\omega_d/3)/K$ and $\xi_3=\epsilon_3/K$ represent the detuning and the three-photon drive strength relative to $K$, respectively.

We adopt the sign convention of Refs.~\cite{zhang2017timetranslation,pradoreynoso2025phase}, with $K>0$. This differs by an overall sign from the Hamiltonian used in superconducting-circuit implementations, including the experimental realization of the 3KPO in Ref.~\cite{kwon2026catqutrit}.  
The three-photon drive couples Fock states whose photon numbers differ by three, while the other terms in $\hat H$ conserve photon number. Consequently, the Hamiltonian has a $\mathbb Z_3$ symmetry,
\begin{equation}
\label{eq:Symmetry3}
[\hat H,\hat S]=0,
\qquad
\hat S=\exp\left(\frac{2\pi i}{3}\hat n\right),
\qquad
\hat n=\hat a^\dagger\hat a,
\end{equation}
where each eigenvalue $\omega_s=e^{2\pi is/3}$ of $\hat S$, with $s=0,1,2$, defines an invariant subspace. 

The classical limit is approached as $\xi_3\to\infty$, with $1/\xi_3^2$ playing the role of an effective Planck constant (see Appendix~\ref{App:SemiclassicalScaling}). Keeping $\delta/\xi_3^2$ fixed preserves the shape of the classical phase-space landscape in rescaled coordinates. For the positive values of $\xi_3$ and $\delta$ considered here, the classical phase-space landscape has three equivalent wells, each containing a local minimum. The wells are separated by saddle points, and the origin is a local maximum, as shown in Fig.~\ref{fig:ClassicalRegions}(a).

\subsection{Equally spaced triplets}
\label{subsec:equally_spaced}

Motivated by the factorizations of the two-photon KPO (2KPO) Hamiltonian~\cite{puri2017engineering} and the 3KPO Hamiltonian~\cite{bruno2026threephoton} for $\delta = -\xi_3^2$, we rewrite the 3KPO Hamiltonian in Eq.~(\ref{eq:hamil_3kpo}) for arbitrary detuning as
\begin{equation}
\label{eq:factorization}
\frac{\hat H}{K}=\hat A^\dagger\hat A-M\hat n-\xi_3^2,
\end{equation}
where $\hat A=\hat a^2-\xi_3\hat a^\dagger$ and
\begin{equation}
M=\delta+\xi_3^2.
\label{Eq:M}
\end{equation}
As we show below, this combination of parameters plays a central role in the spacing between the eigenvalues. 

Figure~\ref{fig:ClassicalRegions}(b) shows the energy spectrum of the 3KPO as a function of $M$. Below the energy of the saddle points (black solid line), the spectrum organizes into nearly degenerate triplets with energies $E_{k,s}$, where $k=0,1,2,3 \ldots$ denotes the triplet. Each triplet contains one state from each of the three symmetry sectors. As $M$ increases, the wells become deeper and accommodate an increasing number of triplets below the saddle-point energy.

Quantum tunneling between the wells produces energy splittings within each triplet, as shown in Fig.~\ref{fig:ClassicalRegions}(c) for $k=0$ and Fig.~\ref{fig:ClassicalRegions}(d) for $k=1$. At small values of $M$, the wells are not deep enough to support the $k=1$ triplet below the saddle-point energy.

As seen in Figs.~\ref{fig:ClassicalRegions}(c)-(d), two levels within each triplet cross at integer values of $M$ \cite{BidhiPreparation}, changing their energy ordering. Between consecutive crossings, the three levels become equally spaced. Our numerical results indicate that the equal-spacing condition occurs near half-integer values of $M$,
\begin{equation}
M_{\mathrm{equal}}^{(k)} \approx \nu+\frac{1}{2},
\qquad \nu\in\mathbb{Z},
\label{eq:Equal}
\end{equation}
with deviations from this relation decreasing as $M$ increases and the system approaches the classical limit. 

In addition, we observe that the ordering of the equally spaced levels depends not only on $M$ but also on the triplet index $k$. For the $k=0$ triplet, for example, we find $E_{0,1}<E_{0,2}<E_{0,0}$ near $M=3/2$ and $E_{0,2}<E_{0,1}<E_{0,0}$ near $M=5/2$ [Fig.~\ref{fig:ClassicalRegions}(c)]. Comparing consecutive triplets near $M=11/2$, we find $E_{0,0}<E_{0,1}<E_{0,2}$ for $k=0$, whereas $E_{1,2}<E_{1,1}<E_{1,0}$ for $k=1$ [cf. Figs.~\ref{fig:ClassicalRegions}(c)-(d)]. As we show in the next section, the ordering of the equally spaced levels determines the direction of chiral circulation.

Figure~\ref{fig:ClassicalRegions}(e) quantifies the deviation from equal energy spacing through
\begin{equation}
 \eta_k=\frac{(E_{k,s_2}-E_{k,s_1})-(E_{k,s_1}-E_{k,s_0})}
{E_{k,s_2}-E_{k,s_0}}, 
\label{Eq:quantifySpacing}
\end{equation}
where $E_{k,s_0} \leq E_{k,s_1} \leq E_{k,s_2}$ are the energies within the $k$th triplet  arranged in ascending order. Equal spacing corresponds to $\eta_k=0$. The solid curves show $|\eta_k|$ as a function of $M$ for $k=0$ and $k=1$, exhibiting sharp minima near half-integer values of $M$. As $M$ increases, the positions of these minima approach the half-integer values indicated by the vertical dashed lines. The circles show $|\eta_k|$ evaluated at exactly half-integer values of $M$. These deviations decrease exponentially with increasing $M$, indicating that the half-integer condition in Eq.~(\ref{eq:Equal}) becomes increasingly accurate.

\section{Chiral circulation}
\label{sec:chiral_circulation}

Quantum tunneling between wells can acquire phases that give rise to interference effects and modify energy-level splittings, as demonstrated in early semiclassical studies of particles in magnetic fields~\cite{jain1988model}. However, in the 2KPO, the overall phase of the effective tunneling amplitude between the two wells can always be eliminated. In this case, quantum interference simply causes the real tunneling amplitude to oscillate and change sign as the detuning varies~\cite{marthaler2007interference}. In contrast, in the 3KPO, the effective tunneling amplitudes between the three phase-space wells are generally complex~\cite{guo2013phasespace,zhang2017timetranslation}.

Here, we construct an effective three-site ring Hamiltonian for each triplet of the 3KPO in a basis of states localized in the three wells. Within this description, we show that the phases of the tunneling amplitudes accumulate around the ring, giving rise to a gauge-invariant loop phase.  We investigate how the spectral configurations identified in the preceding section determine this phase and how tuning the energy spectrum enables control over the direction of chiral circulation.

\subsection{Effective three-state Hamiltonian}

For each triplet $k$, we build three orthonormal states through the discrete Fourier transform
\begin{equation}
|W_{k,j}\rangle=
\frac{1}{\sqrt{3}}
\sum_{s=0}^{2}
\omega^{js}|E_{k,s}\rangle,
\qquad
\omega=e^{2\pi i/3},
\label{eq:WannierStates}
\end{equation}
where $j=0,1,2$ labels the three phase-space wells. With an appropriate choice of the phases of the energy eigenstates, each $|W_{k,j}\rangle$ can be localized in one of the three wells~\cite{zhang2019nonlocal}. These states form a Wannier basis for each triplet, analogous to the localized Wannier states constructed from Bloch states in periodic lattices. The symmetry operator rotates one Wannier state into the next, $\hat S|W_{k,j}\rangle=|W_{k,j+1}\rangle$. 

Each triplet spans an invariant subspace of the full Hamiltonian, allowing a $3\times 3$ representation in the Wannier basis $\{|W_{k,0}\rangle,|W_{k,1}\rangle,|W_{k,2}\rangle\}$, 
\begin{equation}
H_{\mathrm{ring}}^{(k)}=
\begin{pmatrix}
\bar{E}_k & J_k & J_k^*\\
J_k^* & \bar{E}_k & J_k\\
J_k & J_k^* & \bar{E}_k
\end{pmatrix},
\;
\begin{aligned}
\hspace{0.8 cm}  \bar{E}_k &= \tfrac13\sum_{s=0}^{2}E_{k,s},\\
J_k &= \tfrac13\sum_{s=0}^{2}\omega^s E_{k,s},
\end{aligned}
\label{eq:Hring}
\end{equation}
where $\bar{E}_k$ is the mean energy of the triplet and $J_k$ is the complex tunneling amplitude between neighboring phase-space wells. Writing $J_k=|J_k|e^{i\theta_k}$, the eigenvalues of the effective Hamiltonian $H_{\mathrm{ring}}^{(k)}$ are
\begin{equation}
E_{k,s}=\bar{E}_k+
2|J_k|\cos\left(\theta_k-\frac{2\pi s}{3}\right). 
\label{eq:RingEnergies}
\end{equation}

\subsection{Effective flux}
\label{Sec:LoopPhase}

Consider the closed path $0\to2\to1\to0$ and the convention that $\langle W_{k,i}|\hat H_{\rm ring}^{(k)}|W_{k,j}\rangle$ is the hopping amplitude from well $j$ to well $i$. Since each hopping amplitude in this direction is $J_k=|J_k|e^{i\theta_k}$, their product is $J_k^3=|J_k|^3e^{3i\theta_k}$. The total phase accumulated around the ring is therefore
\begin{equation}
\Phi_k=\arg(J_k^3)=3\theta_k\pmod{2\pi}.
\label{eq:LoopPhase}
\end{equation}
Traversing the ring in the opposite direction changes the sign of the phase, $\Phi_k^{\text{reverse}}=\arg((J^*_k)^3)$. The loop phase is gauge invariant, as shown in Appendix~\ref{app:GaugeInvariance}, and is analogous to the Aharonov–Bohm phase acquired by a charged particle encircling a magnetic flux. In the 3KPO, however, this phase originates from quantum tunneling between the phase-space wells in the absence of an externally applied magnetic field. Related semiclassical studies of tunneling in magnetic fields have connected the phase accumulated along closed tunneling paths to the areas enclosed by the trajectories~\cite{jain1988model,zhao2026magnetic}.

We note that, unlike a spatial ring threaded by a magnetic flux, the 3KPO can exhibit chiral circulation without breaking time-reversal symmetry. This can be understood from the fact that the Fock states are invariant under time reversal, so the time-reversal operator in the Fock basis is simply complex conjugation. Since the rotating-frame Hamiltonian in Eq.~\eqref{eq:hamil_3kpo} is real in this basis, it is invariant under time reversal. In the Wannier basis, the Hamiltonian is generally complex, but time reversal involves both complex conjugation and the exchange of wells $j=1$ and $j=2$, leaving the Hamiltonian invariant.

Equations~\eqref{eq:RingEnergies}-\eqref{eq:LoopPhase} reveal a direct connection between the loop phase $\Phi_k$ and the spectral structure of each triplet. Equally spaced energy levels correspond to $\Phi_k=\pm\pi/2$, consistent with the conditions for perfect chiral transfer in three-site rings~\cite{koch2010timereversal,liu2015quantum,palaiodimopoulos2024chiral}. Combining this result with Eq.~\eqref{eq:Equal}, we find that near half-integer values of $M$, the loop phase approaches $\pm\pi/2$,
\begin{equation}
 M\simeq\nu+\frac12
\quad\Longrightarrow\quad
\Phi_k\simeq\pm\frac{\pi}{2}\pmod{2\pi}.   
\end{equation} 

\begin{figure*}
    \includegraphics[width = \textwidth]{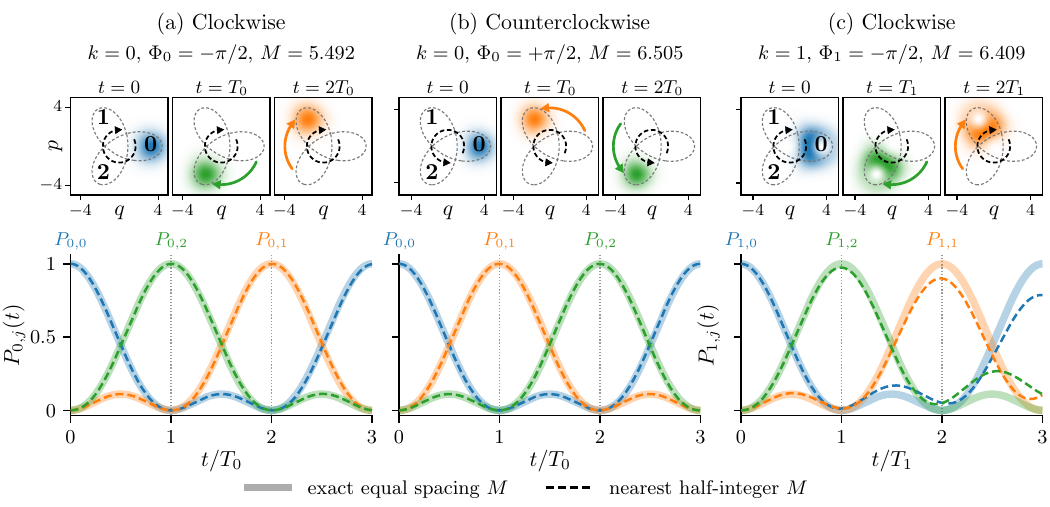}
    \caption{Chiral circulation in the three-photon Kerr parametric oscillator. 
    The upper panels show snapshots of the Husimi distribution at $t=0$, $T_k$, and $2T_k$  for equally spaced energy levels, starting from the Wannier state $|W_{k,0}\rangle$, localized in well $j=0$. 
    The lower panels show the populations $P_{k,j}(t)$, with $j=0,1,2$, over a full circulation period $3T_k$. Thick solid lines correspond to the exact values of $M$ yielding equally spaced energy levels within each triplet, while dashed lines correspond to the nearest half-integer values of $M$. 
    Time is measured in units of the transfer time $T_k$ evaluated at the exact equal-spacing point. We use $\xi_3=0.822$, following Ref.~\cite{kwon2026catqutrit}, and indicate the values of $M=\delta+\xi_3^2$ in the upper panels. 
    (a) Clockwise circulation for the lowest triplet, $k=0$, with loop phase $\Phi_0=-\pi/2$ and $T_0=35.8/K$. 
    (b) Counterclockwise circulation for the same triplet with $\Phi_0=+\pi/2$ and $T_0=60.98/K$. 
    (c) Clockwise circulation for the first excited triplet, $k=1$, near the same Hamiltonian parameters as in (b), with $\Phi_1=-\pi/2$ and $T_1=2.65/K$, illustrating the reversal of chirality between consecutive triplets.  
    }
    \label{fig1}
\end{figure*}

Tables~\ref{tab:EqualSpacingK0} and \ref{tab:EqualSpacingK1} in Appendix~\ref{app:Tables} list the numerically determined values of $M$ yielding equally spaced levels for the $k=0$ and $k=1$ triplets, respectively, together with their deviations from the nearest half-integer and the corresponding loop phases. As anticipated from Fig.~\ref{fig:ClassicalRegions}(e), the deviations from half-integer values decrease with increasing $M$. The tables also reveal that the sign of the loop phase alternates both between successive equally spaced configurations within a given triplet as $M$ increases  and between consecutive triplets at nearly the same $M$. As we demonstrate in the next subsection, the sign of $\Phi_k$ determines the direction of chiral circulation. 

\subsection{Chiral circulation with equally spaced levels}
\label{Sec:ChiralEequal}

We now examine in Fig.~\ref{fig1} the dynamics for the two lowest triplets, $k=0,1$. We initialize the system in the Wannier state  
\begin{equation}
|\Psi(0)\rangle=|W_{k,0}\rangle
=\frac{1}{\sqrt{3}}\sum_{s=0}^{2}|E_{k,s}\rangle,
\end{equation}
localized in well $j=0$, and monitor the populations of the three wells
\begin{equation}
P_{k,j}(t)=
\left|
\langle W_{k,j}|e^{-i\hat H t}|W_{k,0}\rangle
\right|^2,
\label{eq:WellPopulations}
\end{equation}
where time is measured in units of $1/K$. The upper panels show the evolution of the Husimi distribution in phase space, while the lower panels display the corresponding Wannier-state populations.

\subsubsection{Triplet $k=0$}

We first consider the lowest triplet, $k=0$. In Fig.~\ref{fig1}(a), the loop phase is $\Phi_0=-\pi/2$, corresponding to $\theta_0=-5\pi/6$. Equation~\eqref{eq:RingEnergies} then gives $E_{0,0}<E_{0,1}<E_{0,2}$, with equally spaced levels separated by $\Delta E_0=\sqrt{3}|J_0|$. The evolved state is
\[
|\Psi(t)\rangle={\cal N} \big(
|E_{0,0}\rangle+e^{-i\Delta E_0t}|E_{0,1}\rangle
+e^{-2i\Delta E_0t}|E_{0,2}\rangle\big),
\]
where ${\cal N} =e^{-iE_{0,0}t}/\sqrt{3}$. At time
\begin{equation}
T_0=\frac{2\pi}{3\Delta E_0}
=\frac{2\pi}{3\sqrt3|J_0|}, 
\label{Eq:T0}
\end{equation}
the relative phases become $e^{-i\Delta E_0T_0}=\omega^2$ and $e^{-2i\Delta E_0T_0}=\omega$. These are the coefficients defining the Wannier state $|W_{0,2}\rangle$, so the initial state is completely transferred to well $2$,  
\[
|\Psi(T_0)\rangle=e^{-iE_{0,0}T_0}|W_{0,2}\rangle.
\]
At $2T_0$, the state reaches $|W_{0,1}\rangle$, up to an overall phase, and at $3T_0$ it returns to $|W_{0,0}\rangle$, completing the clockwise circulation $0\to2\to1\to0$.

The direction is reversed for the configuration shown in Fig.~\ref{fig1}(b), where $\Phi_0=+\pi/2$ and $\theta_0=-\pi/2$. The energy ordering becomes $E_{0,1}<E_{0,0}<E_{0,2}$, and the time-evolved state is
\[
|\Psi(t)\rangle={\cal N}
\left(
|E_{0,0}\rangle
+e^{i\Delta E_0t}|E_{0,1}\rangle
+e^{-i\Delta E_0t}|E_{0,2}\rangle
\right).
\]
At the transfer time $T_0$ given again by Eq.~\eqref{Eq:T0}, the relative phases reproduce the coefficients of $|W_{0,1}\rangle$. The state subsequently reaches $|W_{0,2}\rangle$ at $2T_0$ and returns to $|W_{0,0}\rangle$ at $3T_0$, completing the counterclockwise circulation $0\to1\to2\to0$.

\subsubsection{Triplet $k=1$}

An interesting feature of the 3KPO is that the circulation direction alternates between consecutive triplets at nearly the same Hamiltonian parameters. Our numerical calculations show that the tunneling amplitudes of consecutive triplets satisfy 
\begin{equation}
J_{k+1}/J_k\simeq-c_k, \qquad c_k>0,
\end{equation}
with the approximation becoming increasingly accurate as $M$ increases. Since $\Phi_k=\arg(J_k^3)$, this relation implies
\begin{equation}
 \Phi_{k+1}-\Phi_k\simeq\pi\pmod{2\pi} ,  
\end{equation}
explaining the reversal of the circulation direction between consecutive triplets. This behavior is illustrated in Fig.~\ref{fig1}(c), where the first excited triplet $k=1$ exhibits clockwise circulation, $0\to2\to1\to0$, in contrast to the counterclockwise circulation of the lowest triplet $k=0$ in Fig.~\ref{fig1}(b), at nearly the same Hamiltonian parameters.

More generally, our numerical results for the triplets below the saddle-point energy indicate a simple dependence of the loop phase on both $M$ and $k$,
\begin{equation}
\Phi_k\simeq\pi(M+k)\pmod{2\pi},
\label{eq:PhiApprox}
\end{equation}
with deviations that decrease as $M$ increases. This expression is consistent with the level crossings at integer values of $M$, the equal spacing near half-integer values of $M$, and the alternating chirality between consecutive triplets. In particular, for the equally spaced configurations near $M=\nu+1/2$, the direction of circulation is determined by the parity of $\nu+k$,
\begin{equation}
\begin{cases}
\nu+k \text{ even}: & \text{counterclockwise},\\[4pt]
\nu+k \text{ odd}: & \text{clockwise}.
\end{cases}
\label{eq:ChiralityParity}
\end{equation}

These results show that the direction of chiral circulation can be controlled either by tuning $M$ or by selecting a different triplet. The transfer time, in turn, is determined by the magnitude of the tunneling amplitude $|J_k|$. As the wells become deeper, tunneling is suppressed, leading to smaller energy splittings and longer transfer times.

Comparing Figs.~\ref{fig1}(b) and \ref{fig1}(c), we also find that the transfer time for the $k=1$ triplet is approximately 23 times shorter than for the $k=0$ triplet at nearly the same Hamiltonian parameters. However, the larger differences between the solid and dashed curves for $k=1$ indicate that the half-integer approximation for $M$ is less accurate for this triplet. From an experimental perspective, using excited triplets can thus reduce the transfer time and mitigate the effects of dissipation, although preparing a localized state within an excited triplet may be more challenging.

\subsection{Perfect state transfer beyond equally spaced levels}
\label{Sec:ChiralNotEqual}

Equally spaced levels are sufficient but not necessary for perfect state transfer. Perfect transfer from $|W_{k,j}\rangle$ to  $|W_{k,j\pm1}\rangle$ at time $\tau_k$ simply requires that
\begin{eqnarray}
e^{-i\hat H\tau_k}|W_{k,j}\rangle &=&\frac{1}{\sqrt{3}}\sum_{s=0}^{2}
\omega^{js}e^{-iE_{k,s}\tau_k}|E_{k,s}\rangle \nonumber \\
&=&e^{i\gamma_k}|W_{k,j\pm1}\rangle,
\end{eqnarray}
where $\gamma_k$ is an overall phase. Comparing the  coefficients of the energy eigenstates on both sides, we obtain
\begin{equation}
e^{-iE_{k,s}\tau_k}=e^{i\gamma_k}\omega^{\pm s},
\qquad s=0,1,2.
\end{equation}
For $s=0$, this equation gives the overall phase
$e^{i\gamma_k}=e^{-iE_{k,0}\tau_k}$. Substituting this
expression into the equation above, we find
\begin{equation}
e^{-i(E_{k,s}-E_{k,0})\tau_k}=\omega^{\pm s} = e^{\pm 2\pi i s/3},
\qquad s=1,2.
\label{eq:PhaseCondition}
\end{equation}
Since phases are defined modulo $2\pi$, this condition is equivalent to
\begin{equation}
(E_{k,s}-E_{k,0})\tau_k
=\mp\frac{2\pi s}{3}+2\pi m_s,
\qquad s=1,2,
\label{eq:PhaseConditionMod}
\end{equation}
where $m_s$ are integers and the upper (lower) sign corresponds to counterclockwise (clockwise) circulation. The freedom to choose the integers $m_s$ independently allows the relative phases required for perfect state transfer to be attained even when the energy levels are not equally spaced.

\begin{figure}[h]
    \includegraphics[width = 0.95\linewidth]{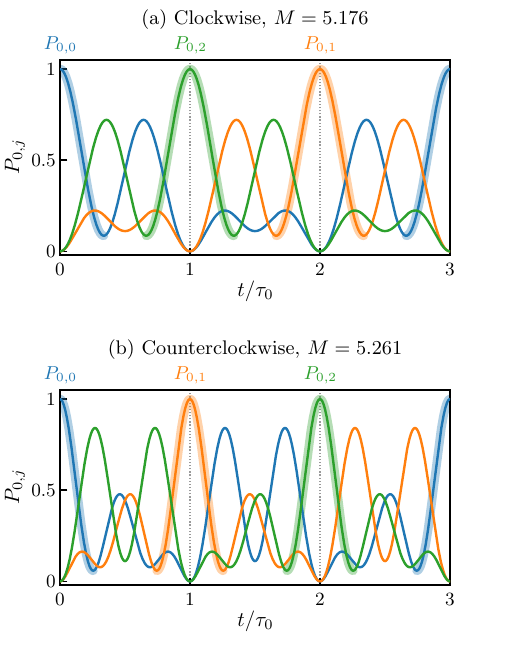}
\caption{Perfect cyclic transfer for unequally spaced energy levels in the lowest triplet ($k=0$) of the 3KPO at $\xi_3=0.822$. 
(a) Clockwise circulation for $M=5.176$, $\delta=4.500$, and $\Phi_0=-0.818\pi$. 
(b) Counterclockwise circulation for $M=5.261$, $\delta=4.586$, and $\Phi_0=-0.732\pi$. 
Time is measured in units of $\tau_0$, which is the shortest time at which Eq.~(\ref{eq:PhaseConditionMod}) is satisfied. We have $\tau_0=80.9/K$ in (a) and $\tau_0=115.06/K$ in (b). The shaded lines highlight successive perfect transfers.}
\label{fig:gen_chiral}
\end{figure}

Two examples are shown in Fig.~\ref{fig:gen_chiral}. In contrast to the dynamics in Fig.~\ref{fig1}, the populations exhibit additional oscillations between successive perfect transfers, where $P_{0,j}=1$ for one of the wells. Although the sign of $\Phi_0$ still determines the initial direction of population flow, it no longer determines the direction of perfect cyclic transfer. In both panels, $\Phi_0<0$ and the population initially flows preferentially from well $j=0$ to well $j=2$, corresponding to clockwise circulation. However, the sequence of perfect transfers follows the clockwise path $0\to2\to1\to0$ in Fig.~\ref{fig:gen_chiral}(a) and the counterclockwise path $0\to1\to2\to0$ in Fig.~\ref{fig:gen_chiral}(b).

To determine the minimum transfer time for a fixed tunneling strength $|J_k|$, we use Eq.~(\ref{eq:PhaseConditionMod}) to write
\begin{equation}
E_{k,s}-E_{k,0}
=\frac{2\pi}{3\tau_k}\ell_s,
\qquad \ell_s=3m_s\mp s,
\label{eq:IntegerSpectrum}
\end{equation}
with $\ell_0=0$. The integers $\ell_s$ have distinct residues modulo three. Consequently, the three energies are distinct and the adjacent spacings of the ordered energies are integer multiples of $2\pi/(3\tau_k)$.

From the eigenvalues of the effective three-site Hamiltonian, we have
\begin{equation}
\sum_{s=0}^{2}(E_{k,s}-\bar E_k)^2
=6|J_k|^2.
\end{equation}
Using the identity
\begin{equation}
\sum_{s<s'}(E_{k,s}-E_{k,s'})^2
=3\sum_{s=0}^{2}(E_{k,s}-\bar E_k)^2,
\end{equation}
we obtain
\begin{equation}
\sum_{s<s'}(E_{k,s}-E_{k,s'})^2
=18|J_k|^2.
\end{equation}
Substituting Eq.~(\ref{eq:IntegerSpectrum}) gives
\begin{equation}
\tau_k=\frac{2\pi}{3\sqrt{18}|J_k|}
\sqrt{\sum_{s<s'}(\ell_s-\ell_{s'})^2}.
\end{equation}
Let $d_1$ and $d_2$ denote the adjacent differences between the three integers $\ell_s$ arranged in ascending order. In Fig.~\ref{fig:gen_chiral}, the ratio $d_1{:}d_2$ is $4{:}1$ in (a) and $5{:}2$ in (b). Since the integers are distinct, $d_1,d_2\geq1$, and therefore
\begin{equation}
\sum_{s<s'}(\ell_s-\ell_{s'})^2
=d_1^2+d_2^2+(d_1+d_2)^2\geq6.
\end{equation}
Equality holds only when $d_1=d_2=1$, corresponding to three consecutive integers and, hence, equally spaced energy levels. It follows that
\begin{equation}
\tau_k\geq\frac{2\pi}{3\sqrt{3}|J_k|}=T_k,
\end{equation}
where $T_k$ is the transfer time for equally spaced levels given in Eq.~(\ref{Eq:T0}).  Thus, for a fixed tunneling strength $|J_k|$, equally spaced levels enable the fastest perfect state transfer. This makes these particular configurations advantageous for experimental implementations, where longer transfer times can increase the effects of dissipation.

\subsection{Qutrit X-gate}
\label{Sec:qutrit_x}

The three Wannier states within a given triplet span a three-dimensional Hilbert space and can serve as the logical states of a qutrit, $|j\rangle_L\equiv|W_{k,j}\rangle$, with $j=0,1,2$. In this encoding, perfect chiral circulation cyclically permutes the three logical states, implementing the qutrit X-gate, $\hat X_3$, for counterclockwise circulation, or its inverse, $\hat X_3^\dagger$, for clockwise circulation, where 
\begin{equation}
X_3 =
\begin{pmatrix}
0&0&1\\
1&0&0\\
0&1&0
\end{pmatrix}
\end{equation}
is the matrix representation of the qutrit X-gate in the Wannier basis. 

For the equally spaced spectral configurations discussed in Sec.~\ref{Sec:ChiralEequal}, these gates are implemented by the free evolution generated by the 3KPO Hamiltonian. At the transfer time $T_k=2\pi/(3\Delta E_k)$, the evolution operator restricted to the $k$th triplet is
\begin{equation}
\hat U_k(T_k)=
e^{i\gamma_k}
\begin{cases}
\hat X_3,&\Phi_k=+\pi/2,\\[4pt]
\hat X_3^\dagger,&\Phi_k=-\pi/2.
\end{cases}
\end{equation}
where $\gamma_k$ is an overall phase.

These gates can also be implemented for the unequally spaced spectral configurations discussed in Sec.~\ref{Sec:ChiralNotEqual}, but require a longer evolution time $\tau_k>T_k$ for the same tunneling strength $|J_k|$.

The logical operations associated with the 3KPO dynamics depend on the choice of encoding. If the qutrit is instead encoded in the three symmetry-sector eigenstates, as in Refs.~\cite{bruno2026threephoton,kwon2026catqutrit}, the evolution described above implements the qutrit phase gate $\hat Z_3$ or its inverse. In Appendix~\ref{app:gate}, we discuss the roles of the $\hat X_3$ and $\hat Z_3$ operators in the two encodings and the logical errors induced by single-photon loss.

\section{Chiral circulation under experimental conditions} 
\label{sec:experimental_conditions}

The perfect chiral circulation discussed in the previous section assumes an ideal 3KPO and an initial Wannier state localized in one of its three phase-space wells. In an experimental realization, however, the circulation can be affected by photon loss, corrections to the ideal Hamiltonian, and imperfect initial-state preparation. Motivated by the recent experimental realization of a 3KPO in superconducting circuits~\cite{kwon2026catqutrit}, we now investigate the robustness of chiral circulation under experimentally relevant conditions.

The effective Hamiltonian describing the experimental 3KPO in Ref.~\cite{kwon2026catqutrit} is 
\begin{eqnarray}
\label{eq:higher_hamil}
\hat H^{\text{exp}} &=& \Delta^{\text{exp}}\hat a^\dagger\hat a - \frac{K^{\text{exp}}}{2}\hat a^{\dagger 2}\hat a^2 +\frac{\epsilon_3^{\text{exp}}}{2} \left[ \left(\hat a^{\dagger 3}+ \hat a^3\right) \right. \nonumber \\
&+& \left. \varepsilon \left(\hat a^{\dagger 4} \hat{a}+ \hat{a}^\dagger \hat{a}^4\right) \right].
\end{eqnarray}
The term proportional to $\varepsilon$ accounts for higher-order nonlinear processes that modify the ideal 3KPO Hamiltonian while preserving its $\mathbb{Z}_3$ symmetry.

Using the parameter transformations $K=K^{\mathrm{exp}}/2$, $\delta=2\Delta^{\mathrm{exp}}/K^{\mathrm{exp}}$, and $\xi_3=\epsilon_3^{\mathrm{exp}}/K^{\mathrm{exp}}$, we can write $\hat H^{\mathrm{exp}}=-\hat H_\varepsilon$, where
\begin{equation}
\hat H_\varepsilon=\hat H
-K\xi_3\varepsilon
\left(\hat a^{\dagger 4}\hat a
+\hat a^\dagger\hat a^4\right),
\label{eq:corrected_hamil}
\end{equation}
and $\hat H$ is the ideal 3KPO Hamiltonian in Eq.~\eqref{eq:hamil_3kpo}. The overall negative sign  leaves the eigenstates unchanged but reverses the energy spectrum and the direction of unitary evolution. Consequently, clockwise and counterclockwise circulation are interchanged in the experimental convention.

To investigate the effects of single-photon loss, we consider the Lindblad master equation
\begin{equation}
    \label{eq:master_equation}
    \frac{d\hat{\rho}}{dt}
    =
    -i [\hat{H}_{\varepsilon},\hat{\rho}]
    +
    \kappa\left(
        \hat{a}\hat{\rho}\hat{a}^{\dagger}
        -\frac{1}{2}
        \left\{\hat{a}^{\dagger}\hat{a},\hat{\rho}\right\}
    \right),
\end{equation}
where $\hat{\rho}$ is the density matrix and $\kappa$ is the single-photon loss rate, related to the relaxation time by $T_{\text{relax}}=1/\kappa$. Following Ref.~\cite{kwon2026catqutrit}, the experimentally motivated parameters that we use in 
our analysis are listed in Table~\ref{tab:experimental_parameters}.
\begin{table}[h]
\centering
\caption{Experimental parameters of the 3KPO~\cite{kwon2026catqutrit}, expressed in the convention of Eq.~(\ref{eq:hamil_3kpo}) with $K= K^{\rm exp}/2.$ }
\label{tab:experimental_parameters}
\begin{tabular}{lc}
\hline\hline
Parameter & Our convention \\ 
\hline 
Kerr coefficient 
& $K/2\pi=0.73{\rm MHz}$ \\
Three-photon drive & $\xi_3=0.822$ \\
Detuning & $\delta=0.06$--$6.92$ \\
Photon loss rate & \hspace{0.3 cm} $\kappa/K=0.0484$ \\
Higher-order correction & $\varepsilon=-0.05$ \\
\hline\hline
\end{tabular}
\end{table}

Equation~(\ref{eq:master_equation}) is solved numerically in the basis of the 30 lowest-energy eigenstates of $\hat H_\varepsilon$, obtained by diagonalizing the Hamiltonian in a Fock space of dimension 110 for both $\varepsilon=0$ and $\varepsilon=-0.05$. We verified that increasing the number of retained eigenstates does not affect the results.

For $\varepsilon\neq0$, special care is required when choosing the Fock-space cutoff. The matrix elements of the higher-order correction grow asymptotically as $n^{5/2}$, whereas those of the Kerr term grow as $n^2$. As a result, the Hamiltonian is unbounded from below (see Appendix~\ref{app:higher_order}). For sufficiently large Fock-space dimensions, eigenstates associated with large photon numbers appear at energies below those of the states localized in the three phase-space wells. We therefore choose Fock-space cutoffs that are sufficiently large to ensure convergence of the results for the triplets of interest, but small enough to avoid the appearance of these additional low-energy states.

\subsection{Chiral circulation in the presence of photon loss}

We first investigate the effects of single-photon loss on chiral circulation in the ideal 3KPO, neglecting the higher-order correction, $\varepsilon=0$.  We focus on the lowest-energy triplet, $k=0$, and monitor the populations of its three Wannier states, 
\begin{equation}
   P_{0,j}(t)
=
\langle W_{0,j}|\hat{\rho}(t)|W_{0,j}\rangle,
\qquad j=0,1,2. 
\label{eq:well_pop_loss}
\end{equation}

We compare the dynamics of the following three initial states localized around well $0$. They are the Wannier state $|W_{0,0}\rangle$ and two experimentally motivated approximations to it, a coherent state and a squeezed state. 
\begin{enumerate}
    \item {\bf Wannier state}: The Wannier state $|W_{0,0}\rangle$ provides the reference for ideal chiral circulation. 
    
    \item {\bf Coherent state}: Since preparing an exact Wannier state may be challenging experimentally, we also consider a coherent state $|\alpha_0\rangle$ centered at the classical minimum of well $0$,
\begin{equation}
\label{eq:coherent}
  |\alpha_0\rangle=\hat D(\alpha_0)|0\rangle ,  
\end{equation}
where $\hat D(\alpha_0)=\exp(\alpha_0\hat a^\dagger-\alpha_0^*\hat a)$ is the displacement operator and $\alpha_0$ is the complex phase-space amplitude of the minimum. Unlike the Wannier state, the coherent state generally overlaps with several energy eigenstates.

\item {\bf Squeezed state}: The coherent state has isotropic quantum fluctuations, whereas the Kerr nonlinearity and three-photon drive can produce anisotropic fluctuations around the classical minimum. To account for these effects, we consider a displaced squeezed vacuum~\cite{bruno2026threephoton},
\begin{equation}
    |\psi_{\mathrm{sq}} \rangle
=\hat D(\alpha_0) \hat{\mathcal S} (\zeta_0)|0\rangle,
\label{eq:squeezed_initial}
\end{equation}
where
\[
\hat{\mathcal S} (\zeta_0)
=
\exp\left[
\frac{1}{2}\left(
\zeta_0^*\hat a^2-\zeta_0\hat a^{\dagger2}
\right)
\right]
\]
is the squeezing operator. The parameter $\zeta_0=re^{i\vartheta}$ determines the squeezing strength $r$ and its orientation in phase space through $\vartheta$ (see details in Appendix \ref{app:squeezing}).
\end{enumerate}

Figure~\ref{fig3}(a) shows the populations $P_{0,j}(t)$ for $\xi_3=0.822$ and $\varepsilon=0$. We choose $M=1.4033$, corresponding to $\delta=0.7276$, for which the energy levels of the lowest triplet are equally spaced and $\Phi_0=-\pi/2$. The thin gray curves show the loss-free evolution starting from the Wannier state $|W_{0,0}\rangle$. In this case, the state undergoes perfect clockwise circulation, reaching well $2$ at $t=T_0$, well $1$ at $t=2T_0$, and returning to well $0$ at $t=3T_0$, where $T_0$ is defined in Eq.~\eqref{Eq:T0}.

In the presence of single-photon loss, with $\kappa/K=0.0484$, the solid colored curves in Fig.~\ref{fig3}(a) show the evolution starting from the Wannier state $|W_{0,0}\rangle$, while the circles and triangles correspond to the coherent and displaced squeezed initial states, respectively. Although photon loss reduces the population transferred to each well, the direction of circulation is preserved. The close agreement between the results for the three initial states indicates that the preparation of an exact Wannier state is not required to observe chiral circulation.

\begin{figure*}
     \includegraphics[width = \textwidth]{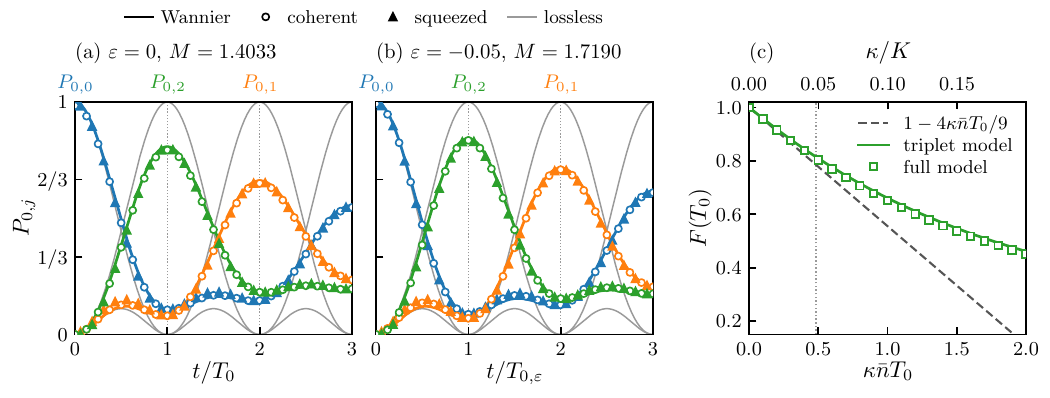}
    \caption{Chiral circulation and transfer fidelity in the presence of single-photon loss for $\xi_3=0.822$.
    (a)-(b) Time evolution of the Wannier-state populations $P_{0,j}(t)$ for equally spaced energy levels of the lowest triplet and $\kappa/K=0.0484$. 
    (a) Without the higher-order driving term ($\varepsilon=0$) and  $M=1.4033$ ($\delta=0.7276$). 
    (b) With the higher-order driving term ($\varepsilon=-0.05$) and the retuned value $M=1.7190$ ($\delta=1.0433$). 
    In both panels, the initial states are the Wannier state $|W_{0,0}\rangle$ of the respective Hamiltonian (solid colored lines), the coherent state $|\alpha_0\rangle$ of Eq.~(\ref{eq:coherent}) (circles), and the displaced squeezed state $|\psi_{\rm sq}\rangle$ of Eq.~(\ref{eq:squeezed_initial}) (triangles). The values of $\alpha_0$ and $\zeta_0$ are listed in Table~\ref{tab:initial_states} of Appendix~\ref{app:squeezing}. The thin gray lines show the loss-free evolution starting from the Wannier state.
    Time is measured in units of the loss-free transfer time, (a) $T_0=4.76/K$ and (b) $T_{0,\varepsilon}=4.23/K$.
    (c) Transfer fidelity $F(T_0)$ defined in Eq.~(\ref{eq:transfer_fidelity}) for the parameters of (a), as a function of $\kappa\bar n T_0$ (bottom axis) and $\kappa/K$ (top axis).
    The open squares and solid green line show the numerical results obtained from the full master equation and the model restricted to the lowest triplet, respectively. The dashed line shows the analytical approximation in Eq.~(\ref{Eq:Fidel}), and the vertical dotted line marks the experimental value $\kappa/K=0.0484$.
  }
    \label{fig3}
\end{figure*}

\subsection{Effects of higher-order nonlinearities}

We next investigate the influence of the higher-order driving term present in the experimental Hamiltonian, taking $\varepsilon=-0.05$. This term preserves the threefold rotational symmetry of the Hamiltonian, since it couples Fock states whose photon numbers differ by three. However, it modifies the energy spectrum and therefore the relation between the driving amplitude and detuning required for equally spaced triplets. 

Before investigating the effects of single-photon loss, we first need to identify the spectral conditions for perfect chiral circulation in the presence of the higher-order correction. For this purpose, we consider the isolated system ($\kappa=0$) and retain the definition $M=\delta+\xi_3^2$ introduced for $\varepsilon=0$. Fixing the driving amplitude at the experimental value $\xi_3=0.822$, we vary the detuning and identify the values of $M$ for which the energy levels of the lowest triplet are equally spaced by solving $\eta_0=0$, with $\eta_k$ defined in Eq.~(\ref{Eq:quantifySpacing}). As shown in Appendix~\ref{app:higher_order}, the equal-spacing configurations persist in the presence of the higher-order correction, but their locations are shifted away from those obtained for $\varepsilon=0$. This means that equally spaced configurations are no longer pinned near half-integer values of $M$.

To compare with the dynamics in Fig.~\ref{fig3}(a), we select an equally spaced configuration with the same direction of circulation ($\Phi_0=-\pi/2$). This occurs at $M=1.7190$, corresponding to $\delta=1.0433$. The corresponding transfer time is $T_{0,\varepsilon}=4.23/K$, which is shorter than the transfer time $T_0=4.76/K$ obtained for $\varepsilon=0$.

The shorter transfer time can be understood by examining how the higher-order driving term modifies the classical phase-space structure. As discussed in Appendix~\ref{app:higher_order}, the correction shifts the minima of the three wells toward the origin and makes the wells shallower. This increases $|J_0|$ and accounts for the shorter transfer time. The change in the position of the minima is also reflected in a smaller mean photon number of the quantum states localized in the wells.

Figure~\ref{fig3}(b) shows the populations $P_{0,j}(t)$ for the corrected Hamiltonian. The thin gray curves show the loss-free evolution starting from the Wannier state $|W_{0,0}\rangle$, confirming that perfect chiral circulation is recovered by adjusting the value of $M$. In the presence of single-photon loss, we use the same decay rate as in Fig.~\ref{fig3}(a), $\kappa/K=0.0484$, and again compare the dynamics starting from the Wannier, coherent, and displaced squeezed states. Not only does directional transfer persist for all three initial states, but the populations transferred to the successive wells are also larger than those obtained in the absence of the higher-order correction. The improvement in the transfer fidelity is consistent with the reduction in both the mean photon number (from $\bar n=2.10$ for $\varepsilon=0$ to $1.90$ for $\varepsilon=-0.05$) and the transfer time (from $4.76/K$ for $\varepsilon=0$ to $4.23/K$ for $\varepsilon=-0.05$) of the isolated system. Since the instantaneous rate of photon-loss events is $\kappa\langle\hat n\rangle_t$, the expected number of photons lost during a transfer step is approximately $\kappa\bar n T_0$ in the weak-dissipation regime. The reduction in both $\bar n$ and $T_0$ therefore contributes to the improved transfer fidelity.

\subsection{Transfer fidelity under photon loss}

To quantify the effects of dissipation, we now examine the fidelity after one clockwise transfer step, neglecting the higher-order correction to the Hamiltonian ($\varepsilon = 0$).  Starting from the Wannier state $\hat\rho(0)=|W_{0,0}\rangle\langle W_{0,0}|$, we define
\begin{equation}
 F(T_0)=\langle W_{0,2}|\hat\rho(T_0)|W_{0,2}\rangle,
\label{eq:transfer_fidelity}   
\end{equation}
where $T_0$ is the transfer time in Eq.~(\ref{Eq:T0}). In the absence of dissipation, perfect circulation gives $F(T_0)=1$.

For weak single-photon loss, we obtain the leading correction to the transfer fidelity by treating the dissipative term in the master equation perturbatively~\cite{abad2022universal}. Expanding the density matrix to first order in $\kappa$ and evaluating its overlap with the ideal final state gives (see Appendix~\ref{app:fidelity})
\begin{equation}
\label{eq:fidelity_loss}
1-F(T_0) = \kappa\int_0^{T_0} \left[
\langle\hat n\rangle_0(t) - |\langle\hat a\rangle_0(t)|^2 \right]dt +O(\kappa^2),
\end{equation}
where $\langle\cdot\rangle_0(t)$ denotes an expectation value in the loss-free evolved state $|\Psi_0(t)\rangle=e^{-i\hat Ht}|W_{0,0}\rangle$. The integrand measures how strongly the removal of a photon changes the evolving quantum state. 

To obtain an analytical estimate of the transfer fidelity, we project the annihilation operator onto the lowest triplet (see Appendix~\ref{app:gate}). Exploiting the localization of the Wannier states in the three wells, we neglect the off-diagonal matrix elements of the annihilation operator in the Wannier basis and treat the localized states as approximately coherent states. Under these approximations, the integration over one transfer step for equally spaced energy levels gives (see Appendix~\ref{app:fidelity})
\begin{equation}
F(T_0)\simeq 1-\frac{4}{9}\kappa\bar n T_0,
\qquad \kappa\bar n T_0\ll 1,
\label{Eq:Fidel}
\end{equation}
where $\bar n=\langle W_{0,0}|\hat n|W_{0,0}\rangle$ is the mean photon number and the condition $\kappa\bar n T_0\ll1$ ensures the validity of the first-order perturbative expansion in the photon-loss rate. Equation~(\ref{Eq:Fidel}) shows that the leading reduction in transfer fidelity is determined by the loss rate, mean photon number, and transfer time. 

The integrand in Eq.~(\ref{eq:fidelity_loss}) also provides insight into the physical origin of the reduction in fidelity. Within the coherent-state approximation, a state localized in a single well is an eigenstate of the annihilation operator, so that $\langle\hat n\rangle_0=|\langle\hat a\rangle_0|^2$ and the integrand vanishes. In this case, photon loss changes the state only by an overall factor. The reduction in fidelity therefore arises during the 
intermediate stages of the transfer, when the state is in a superposition of Wannier states and photon loss modifies their relative phases, disturbing the quantum interference responsible for perfect chiral circulation.

Figure~\ref{fig3}(c) compares the analytical prediction in Eq.~(\ref{Eq:Fidel}) with the full master-equation dynamics and the reduced model restricted to the lowest triplet, where the Hamiltonian is substituted by $H_{\mathrm{ring}}^{(0)}$ in Eq.~(\ref{eq:Hring}). All three results agree in the weak-loss regime. As $\kappa\bar n T_0$ increases, the analytical expression leads to a stronger reduction in fidelity than observed numerically, indicating that higher-order corrections become important. The close agreement between the full and reduced models over the plotted range shows that the lowest-triplet description captures very well the dominant effects of photon loss on the transfer fidelity.

Our results provide guidance for the experimental realization of chiral circulation. The preparation of an exact Wannier state is not required, and the 
spectral conditions for perfect circulation can be recovered in the presence of higher-order driving corrections by retuning the Hamiltonian parameters. 
Furthermore, Eq.~(\ref{Eq:Fidel}) provides a quantitative criterion for minimizing the effects of photon loss through the selection of Hamiltonian parameters that reduce the product $\bar n T_0$ while maintaining equally spaced energy levels. Based on these findings, we next propose a protocol to observe chiral circulation in a superconducting circuit.

\subsection{Proposal for experimental detection of chiral circulation}

Recent advances in superconducting circuits suggest that chiral circulation in a 3KPO could be observed using existing experimental techniques. Time-resolved Wigner-function tomography was used in Ref.~\cite{iyama2024interference} to observe coherent tunneling between the two phase-space wells of a 2KPO, while Ref.~\cite{kwon2026catqutrit} demonstrated three-photon Rabi oscillations, the preparation of three-component cat states, and Wigner-function tomography in a 3KPO. These experiments provide the main techniques needed to detect the directional state transfer predicted here.

We propose a protocol consisting of three steps: preparation of a state localized in one phase-space well, evolution under the three-photon-driven Hamiltonian, and Wigner-function tomography at successive evolution times. The main experimental challenges concern initial-state preparation and the competition between tunneling and photon loss. 

Our numerical results show that having an exact Wannier state as the initial state is not essential, since coherent and displaced squeezed initial states also exhibit directional transfer, making the preparation requirements less restrictive. One possible approach is to use a phase-controlled single-photon drive to generate a coherent state centered near the selected well. Coherent-state preparation and manipulation have already been demonstrated in 2KPOs~\cite{iyama2024interference}. In the case of the 3KPO, Ref.~\cite{kwon2026catqutrit} demonstrated the preparation of three-component cat states, but not a state localized in a single well. Nevertheless, they identified the preparation of localized states as an important direction for future experiments. 

After preparation, the system would evolve with the three-photon drive held at parameters corresponding to equally spaced levels in the lowest triplet. The evolution would be interrupted after different times, followed by Wigner-function tomography using the displacement and parity-measurement techniques already implemented in Ref.~\cite{kwon2026catqutrit}. The populations of the three wells can then be extracted from the reconstructed phase-space distributions.

Following our result for the transfer fidelity in Eq.~(\ref{Eq:Fidel}), the observation of chiral circulation requires a  transfer time sufficiently short compared to the ratio $T_{\text{relax}}/\bar n$. The experimentally measured energy relaxation time $T_{\mathrm{relax}}=1/\kappa\simeq4.5\,\mu\mathrm{s}$ reported in Ref.~\cite{kwon2026catqutrit} provides a useful benchmark and the mean photon number can be controlled by adjusting the drive parameters, as  demonstrated in the same experiment.

Another consideration is the higher-order driving correction identified in that experiment, which modifies the energy spectrum and shifts the parameter values required for perfect circulation. Our calculations show that directional transfer can nevertheless be recovered by appropriately tuning the system parameters. The proposed experiment would therefore primarily require extending existing state-preparation and control techniques, rather than developing new methods.

\section{Conclusions} 
\label{sec:conclusion}

We have demonstrated that controllable chiral state transfer can be achieved in a single nonlinear oscillator. In a three-photon Kerr parametric oscillator (3KPO), the three phase-space wells act as the sites of an effective ring with complex hopping amplitudes. By tuning the dimensionless drive-frequency detuning $\delta$ and drive amplitude $\xi_3$, we can engineer the energy spectrum and thereby control the speed and direction of state transfer. We identified a simple relation between these parameters, $M=\delta+\xi_3^2 \simeq\nu+1/2$ (with integer $\nu$), for which the energy levels within a triplet become equally spaced, enabling perfect chiral circulation. 

The phase accumulated upon traversing the effective ring defines a gauge-invariant loop phase $\Phi_k$ for each energy triplet $k$. Our studies reveal a simple dependence of this phase on $M$ and  $k$, namely $\Phi_k\simeq\pi(M+k)\pmod{2\pi}$, with deviations that decrease as $M$ increases. This relation accounts for the occurrence of level crossings at integer values of $M$ and equally spaced levels near half-integer values of $M$. In the latter case, $\Phi_k=\pm\pi/2$, with its sign determining the direction of circulation. The relation also explains why the chirality reverses both as $M$ is tuned between consecutive equal-spacing points of a given 
triplet and between consecutive triplets at nearly the same Hamiltonian parameters. A semiclassical analysis of quantum tunneling between the phase-space wells, along the lines of that developed in Ref.~\cite{zhang2017timetranslation} for level crossings in the lowest triplet, could help derive this relation analytically.

The ability to control the direction of circulation  allows us to selectively implement a qutrit X-gate or its inverse. More generally, we showed that perfect cyclic transfer can also occur for unequally spaced energy levels, provided that the relative dynamical phases satisfy specific commensurability conditions. Equal spacing, however, minimizes the transfer time for a fixed tunneling strength.

We also investigated chiral circulation under conditions relevant to the recent experimental realization of the 3KPO in superconducting circuits~\cite{kwon2026catqutrit}, accounting for a higher-order nonlinear correction to the Hamiltonian and single-photon loss. The higher-order correction shifts the spectral configurations, but equally spaced levels can be recovered by retuning the drive frequency. For the experimental loss rate considered, photon loss reduces the transfer fidelity but preserves directional transfer. We also showed that chiral circulation does not require the preparation of an exact Wannier state, as similar dynamics are obtained for experimentally more accessible initial states, such as coherent and displaced squeezed states centered at one of the classical minima. These results support the feasibility of observing chiral circulation in existing superconducting circuits through localized-state preparation and time-resolved Wigner-function tomography.

An interesting direction for future work is to extend the control of chiral state transfer to KPOs with higher driving orders, opening the possibility of implementing qudit gates in a single oscillator. Whether the spectral configurations required for perfect cyclic transfer among the $\mu$ symmetry-related phase-space wells of a $\mu$-photon KPO ($\mu>3$) can be achieved by tuning the drive frequency and amplitude alone or require additional Hamiltonian terms remains an open question.


\begin{acknowledgments}
This work was supported by the U.S. Department of Energy under Grant
No. DE-SC0026657. BV was partially supported by the
Research Corporation Cottrell SEED award CS-SEED-
2025-003.
\end{acknowledgments}

\appendix

\section{Approaching the classical limit}
\label{App:SemiclassicalScaling}

To investigate the classical phase-space structure of the 3KPO, we introduce the dimensionless quadrature operators $\hat q$ and $\hat p$ through
\begin{equation}
\label{eq:ClassicalScaling}
\hat a=\sqrt{\frac{N_{\mathrm{eff}}}{2}}
(\hat q+i\hat p),
\qquad
[\hat q,\hat p]=\frac{i}{N_{\mathrm{eff}}}.
\end{equation}
The parameter $N_{\mathrm{eff}}$ controls the effective magnitude of quantum fluctuations, and the classical limit corresponds to $N_{\mathrm{eff}}\to\infty$. To obtain a finite classical Hamiltonian in this limit, we introduce the rescaled parameters
\begin{equation}
\label{eq:ClassicalParameters}
\delta_{\rm cl}=\frac{\delta}{N_{\mathrm{eff}}},
\qquad
\xi_{3,{\rm cl}}=\frac{\xi_3}{\sqrt{N_{\mathrm{eff}}}},
\end{equation}
and the energy scale $K_{\rm cl}=K N_{\mathrm{eff}}^2$. Keeping $\delta_{\rm cl}$ and $\xi_{3,{\rm cl}}$ fixed as
$N_{\mathrm{eff}}\to\infty$, we obtain the classical Hamiltonian
\begin{equation}
\label{eq:Classical3KPO}
\frac{H_{\rm cl}}{K_{\rm cl}}
=
-\frac{\delta_{\rm cl}}{2}(q^2+p^2)
+\frac14(q^2+p^2)^2
-\frac{\xi_{3,{\rm cl}}}{\sqrt{2}}(q^3-3qp^2).
\end{equation}
Here, $q$ and $p$ are classical phase-space coordinates obtained from the corresponding quadrature operators.

In experimental realizations, however, $N_{\mathrm{eff}}$ is not an independently tunable parameter, and the physical system corresponds to $N_{\mathrm{eff}}=1$. The classical limit can instead be approached by increasing the characteristic photon occupation of the wells through the Hamiltonian parameters. For the 3KPO, this can be achieved by increasing $\xi_3$ while keeping the ratio $\delta/\xi_3^2$ fixed. Under this scaling, the phase-space coordinates grow proportionally to $\xi_3$, and the photon occupation grows as $\xi_3^2$ (see below).

Here, we show how the classical limit can be approached by varying the Hamiltonian parameters at
$N_{\mathrm{eff}}=1$. For $N_{\mathrm{eff}}=1$, we have $[\hat q,\hat p]=i$. Introducing the
rescaled coordinates
\begin{equation}
Q=\frac{q}{\xi_3},
\qquad
P=\frac{p}{\xi_3},
\end{equation}
the classical Hamiltonian becomes
\begin{equation}
\label{eq:AppRescaledHamiltonian}
\frac{H_{\rm cl}}{K\xi_3^4}
=
-\frac{\delta}{2\xi_3^2}(Q^2+P^2)
+\frac14(Q^2+P^2)^2
-\frac{1}{\sqrt{2}}(Q^3-3QP^2).
\end{equation}
The rescaled classical Hamiltonian depends on the parameters only through the ratio $\delta/\xi_3^2$. Consequently, increasing $\xi_3$ while keeping this ratio fixed preserves the shape of the rescaled classical energy landscape.

The corresponding quantum operators $\hat Q=\hat q/\xi_3$ and $\hat P=\hat p/\xi_3$ satisfy
\begin{equation}
\label{eq:AppRescaledCommutator}
[\hat Q,\hat P]=\frac{i}{\xi_3^2}.
\end{equation}
The commutator therefore decreases as $\xi_3$ increases, reproducing the suppression of quantum fluctuations associated with the formal limit $N_{\mathrm{eff}}\to\infty$.

This scaling also increases the characteristic photon occupation. Since the phase-space coordinates $q$ and $p$ grow proportionally to $\xi_3$, the corresponding photon occupation scales as
\begin{equation}
n\sim\frac{q^2+p^2}{2}
\propto\xi_3^2.
\end{equation}
Thus, increasing the three-photon drive strength while keeping $\delta/\xi_3^2$ fixed allows one to approach the classical regime through experimentally accessible parameters, without varying
$N_{\mathrm{eff}}$.

The threefold rotational symmetry becomes explicit in Eq.~(\ref{eq:Classical3KPO}) if we use polar coordinates,
$q=r\cos\theta$ and $p=r\sin\theta$. In this case, the last term in the classical Hamiltonian has the angular dependence
\[
(q^3-3qp^2)=r^3\cos(3\theta).
\]

The stationary points of the classical Hamiltonian determine the structure of the phase space and the energy barriers separating different regions of motion. They are needed for understanding
the quantum dynamics of the 3KPO, particularly tunneling between the wells and the resulting
quantum-state transfer. We obtain these points by solving
$\partial H_{\rm cl}/\partial q=0$ and $\partial H_{\rm cl}/\partial p=0$.

The complete classification of the stationary points and the corresponding classical phases
was presented in Ref.~\cite{pradoreynoso2025phase}. Here, we focus on the region $\delta_{\rm cl} > - 9\xi_{3,{\rm cl}}^2/8$, where the classical Hamiltonian has three equivalent minima. For $\xi_{3,{\rm cl}}>0$, these minima are located at
\begin{equation}
\label{eq:OuterMinima}
\{q_j,p_j\}
=
\left\{r_{\rm min}
\cos \left(\frac{2\pi j}{3}\right), r_{\rm min}
\sin\left(\frac{2\pi j}{3}\right)
\right\},
\end{equation}
where $j=0,1,2$ and
\begin{equation}
\label{eq:RadiusMin}
r_{\rm min}
=
\frac{
3\xi_{3,{\rm cl}}
+\sqrt{9\xi_{3,{\rm cl}}^2+8\delta_{\rm cl}}
}{2\sqrt{2}}.
\end{equation}
Their common energy, expressed in units of $K_{\rm cl}$, is
\begin{equation}
\label{eq:OuterEnergy}
\mathcal E_{\rm min}
=
\frac{H_{\rm cl}(q_j,p_j)}{K_{\rm cl}}
=
-\frac{r_{\rm min}^2}{12}
\left(2\delta_{\rm cl}+r_{\rm min}^2\right).
\end{equation}

The origin $\{q,p\}=\{0,0\}$ is also a stationary point, with zero energy. Its nature changes with the detuning $\delta_{\rm cl}$. For $\xi_{3,{\rm cl}}>0$, there are the following possible scenarios for the origin:

\begin{enumerate}
    \item {\em Origin is  the global minimum.} When $-9\xi_{3,{\rm cl}}^2/8<\delta_{\rm cl}<-\xi_{3,{\rm cl}}^2$, the origin is a global minimum, and three hyperbolic (saddle) points separate it from the outer local minima. 
    
    \item {\em Origin and outer stationary points are global minima.} When $\delta_{\rm cl}=-\xi_{3,{\rm cl}}^2$, the origin and the three outer minima have the same energy. 

    \item {\em Origin is a local minimum.} When $-\xi_{3,{\rm cl}}^2<\delta_{\rm cl}<0$, the three outer minima are the global minima and the origin is a local minimum. The three hyperbolic points still separate the origin from the outer minima.

    \item {\em Origin is a monkey saddle.} At $\delta_{\rm cl}=0$, the three hyperbolic points merge with the origin, which becomes a monkey saddle. There are only the three global minima associated with the wells.

    \item {\em Origin is a local maximum.} For $\delta_{\rm cl}>0$, the origin becomes a local maximum, while three hyperbolic points reappear between neighboring wells. 

\end{enumerate}

The quantum-state transfer mechanisms investigated in this work are relevant to all parameter regimes with three equivalent outer wells. We choose to focus on $\xi_{3,{\rm cl}}>0$ and $\delta_{\rm cl}>0$, corresponding to case (5) described above. Figure~\ref{fig:ClassicalRegions}(a) illustrates the landscape and phase-space structure of this regime.


\section{Gauge invariance of the loop phase}
\label{app:GaugeInvariance}

In Sec.~\ref{Sec:LoopPhase}, we introduced the loop phase $\Phi_k$ associated with the effective three-site ring Hamiltonian for the $k$th energy triplet. Here, we show explicitly that this phase is invariant under arbitrary redefinitions of the phases of the Wannier basis states.

Consider the transformation
\begin{equation}
|W_{k,j}\rangle\longrightarrow |W'_{k,j}\rangle
=e^{i\chi_{k,j}}|W_{k,j}\rangle,
\qquad j=0,1,2,
\label{eq:WannierGauge}
\end{equation}
where $\chi_{k,j}$ are arbitrary real numbers. This change of basis leaves the energy spectrum unchanged, but transforms the Hamiltonian matrix elements according to
\begin{equation}
H_{jj'}^{(k)}=\langle W_{k,j}|\hat H|W_{k,j'}\rangle
\longrightarrow H_{jj'}^{\prime(k)}
=e^{i(\chi_{k,j'}-\chi_{k,j})}H_{jj'}^{(k)}.
\label{eq:HoppingGauge}
\end{equation}
In the Wannier basis used in Eq.~\eqref{eq:Hring}, the three matrix elements $H_{01}^{(k)}$, $H_{12}^{(k)}$, and $H_{20}^{(k)}$ of the path $0\to2\to1\to0$ are equal to $J_k=|J_k|e^{i\theta_k}$. After the transformation, their phases become
\begin{align}
\theta_{01}'&=\theta_k+\chi_{k,1}-\chi_{k,0},\nonumber\\
\theta_{12}'&=\theta_k+\chi_{k,2}-\chi_{k,1},\label{eq:GaugeBondPhases}\\
\theta_{20}'&=\theta_k+\chi_{k,0}-\chi_{k,2}.\nonumber
\end{align}
Although each bond phase depends on the choice of $\chi_{k,j}$, their sum is independent of that choice:
\begin{equation}
\theta_{01}'+\theta_{12}'+\theta_{20}'
=3\theta_k\pmod{2\pi}.
\label{eq:GaugePhaseSum}
\end{equation}
Equivalently, the product of the hopping matrix elements around the oriented loop is unchanged,
\begin{equation}
H_{01}^{\prime(k)}H_{12}^{\prime(k)}H_{20}^{\prime(k)}
=H_{01}^{(k)}H_{12}^{(k)}H_{20}^{(k)}=J_k^3.
\label{eq:GaugeProduct}
\end{equation}
Thus, the loop phase defined in Eq.~\eqref{eq:LoopPhase},
\begin{equation}
\Phi_k=\arg\!\left(H_{01}^{(k)}H_{12}^{(k)}H_{20}^{(k)}\right)
=\arg(J_k^3)=3\theta_k\pmod{2\pi},
\end{equation}
is gauge invariant. For the reverse orientation, $0\to1\to2\to0$, the corresponding product is $(J_k^*)^3$ and the loop phase changes sign. 

\section{Deviation of the equal-spacing points from half-integer values}
\label{app:Tables}
In this appendix, we analyze the deviation of $M=\delta+\xi_3^2$ from the nearest half-integer at the points where the energy levels of the triplets $k=0$ and $k=1$ are equally spaced.
Table~\ref{tab:EqualSpacingK0} [Table~\ref{tab:EqualSpacingK1}] lists these values of $M$, together with the corresponding detuning $\delta$, for $\xi_3=0.822$ and $k=0$ [$k=1$].

\begin{table}[h]
\caption{Values of $M=\delta+\xi_3^2$ at which the lowest triplet ($k=0$) is equally spaced, for $\xi_3=0.822$, $\delta>0$, and $M\leq11$. Here $\delta=M-\xi_3^2$ is the corresponding detuning,
$\Delta M$ is the offset of $M$ from the nearest half-integer, and $\Phi_0$ is the loop phase at $M$.}
\label{tab:EqualSpacingK0}
\begin{ruledtabular}
\begin{tabular}{cccc}
$M$ & $\delta$ & $\Delta M$ & $\Phi_0$ \\
\colrule\noalign{\vskip 3pt}
1.4033040994 & 0.7276200994 & $-9.67\times10^{-2}$ & $-\pi/2$ \\
2.5510039380 & 1.8753199380 & $+5.10\times10^{-2}$ & $+\pi/2$ \\
3.4707951595 & 2.7951111595 & $-2.92\times10^{-2}$ & $-\pi/2$ \\
4.5153525749 & 3.8396685749 & $+1.54\times10^{-2}$ & $+\pi/2$ \\
5.4915467652 & 4.8158627652 & $-8.45\times10^{-3}$ & $-\pi/2$ \\
6.5045944278 & 5.8289104278 & $+4.59\times10^{-3}$ & $+\pi/2$ \\
7.4974446913 & 6.8217606913 & $-2.56\times10^{-3}$ & $-\pi/2$ \\
8.5014275158 & 7.8257435158 & $+1.43\times10^{-3}$ & $+\pi/2$ \\
9.4991911784 & 8.8235071784 & $-8.09\times10^{-4}$ & $-\pi/2$ \\
10.5004619186 & 9.8247779186 & $+4.62\times10^{-4}$ & $+\pi/2$ \\
\end{tabular}
\end{ruledtabular}
\end{table}

\begin{table}[h]
\caption{Same as Table~\ref{tab:EqualSpacingK0} for the first excited triplet ($k=1$) and $M\leq30$. Only values with $M>5.04$ are listed, where this triplet lies below the classical saddle
energy.}
\label{tab:EqualSpacingK1}
\begin{ruledtabular}
\begin{tabular}{cccc}
$M$ & $\delta$ & $\Delta M$ & $\Phi_1$ \\
\colrule\noalign{\vskip 3pt}
5.6132006485 & 4.9375166485 & $+1.13\times10^{-1}$ & $+\pi/2$ \\
6.4087706596 & 5.7330866596 & $-9.12\times10^{-2}$ & $-\pi/2$ \\
7.5609489373 & 6.8852649373 & $+6.09\times10^{-2}$ & $+\pi/2$ \\
8.4576408276 & 7.7819568276 & $-4.24\times10^{-2}$ & $-\pi/2$ \\
9.5265551659 & 8.8508711659 & $+2.66\times10^{-2}$ & $+\pi/2$ \\
10.4828102937 & 9.8071262937 & $-1.72\times10^{-2}$ & $-\pi/2$ \\
11.5106730654 & 10.8349890654 & $+1.07\times10^{-2}$ & $+\pi/2$ \\
12.4932592090 & 11.8175752090 & $-6.74\times10^{-3}$ & $-\pi/2$ \\
13.5041965917 & 12.8285125917 & $+4.20\times10^{-3}$ & $+\pi/2$ \\
14.4973639450 & 13.8216799450 & $-2.64\times10^{-3}$ & $-\pi/2$ \\
15.5016498589 & 14.8259658589 & $+1.65\times10^{-3}$ & $+\pi/2$ \\
16.4989617391 & 15.8232777391 & $-1.04\times10^{-3}$ & $-\pi/2$ \\
17.5006537314 & 16.8249697314 & $+6.54\times10^{-4}$ & $+\pi/2$ \\
18.4995867110 & 17.8239027110 & $-4.13\times10^{-4}$ & $-\pi/2$ \\
19.5002618326 & 18.8245778326 & $+2.62\times10^{-4}$ & $+\pi/2$ \\
20.4998335442 & 19.8241495442 & $-1.66\times10^{-4}$ & $-\pi/2$ \\
21.5001061039 & 20.8244221039 & $+1.06\times10^{-4}$ & $+\pi/2$ \\
22.4999321514 & 21.8242481514 & $-6.78\times10^{-5}$ & $-\pi/2$ \\
23.5000435082 & 22.8243595082 & $+4.35\times10^{-5}$ & $+\pi/2$ \\
24.4999720169 & 23.8242880169 & $-2.80\times10^{-5}$ & $-\pi/2$ \\
25.5000180482 & 24.8243340482 & $+1.80\times10^{-5}$ & $+\pi/2$ \\
26.4999883266 & 25.8243043266 & $-1.17\times10^{-5}$ & $-\pi/2$ \\
27.5000075707 & 26.8243235707 & $+7.57\times10^{-6}$ & $+\pi/2$ \\
28.4999950769 & 27.8243110769 & $-4.92\times10^{-6}$ & $-\pi/2$ \\
29.5000032097 & 28.8243192097 & $+3.21\times10^{-6}$ & $+\pi/2$ \\
\end{tabular}
\end{ruledtabular}
\end{table}

The offset $\Delta M=M-(\nu+\tfrac12)$ is the deviation of $M$ from the nearest half-integer. The loop phase $\Phi_k$ of both triplets alternates between $-\pi/2$ and $+\pi/2$ from one equal-spacing
point to the next. Thus, $\Phi_k$ changes by $\pi$ when $M$ increases by approximately one. At fixed $\xi_3$, this corresponds to a change of the detuning, $\delta = M -\xi_3^2$ by approximately one, so the direction of circulation can be reversed by tuning $\delta$ alone. The deviation $\Delta M$ from the half-integers decreases approximately exponentially consistent with the behavior of $|\eta_k|$ at half-integer $M$ in Fig.~\ref{fig:ClassicalRegions}(e).

\section{Phase gate and bases}
\label{app:gate}

The qutrit operators $\hat X_3$ and $\hat Z_3$ generalize the Pauli operators $\hat X$ and $\hat Z$ of a qubit. While the cyclic shift operator $\hat X_3$, discussed in Sec.~\ref{Sec:qutrit_x}, permutes the logical states,  the phase operator $\hat Z_3$ changes their relative phases. In the Wannier encoding, its action is given by
\begin{equation}
\hat Z_3|W_{k,j}\rangle=\omega^j|W_{k,j}\rangle,
\end{equation}
where $\omega=e^{2\pi i/3}$. Its matrix representation in the Wannier basis is
\begin{equation}
Z_3=
\begin{pmatrix}
1&0&0\\
0&\omega&0\\
0&0&\omega^2
\end{pmatrix}.
\end{equation}

The phase operator $\hat Z_3$ is closely related to the action of single-photon loss in the Wannier encoding. Due to the $\mathbb Z_3$ symmetry of the system, the diagonal matrix elements of the annihilation operator in the Wannier basis satisfy
\begin{equation}
\label{eq:a_wannier}
\langle W_{k,j}|\hat a|W_{k,j}\rangle
=\omega^j b_k,
\end{equation}
where $b_k=\langle W_{k,0}|\hat a|W_{k,0}\rangle$. When the Wannier states are strongly localized in their respective phase-space wells, the off-diagonal matrix elements $\langle W_{k,i}|\hat a|W_{k,j}\rangle$, with $i\neq j$, are expected to be small compared with the diagonal ones. Neglecting these elements, we obtain
\begin{equation}
\label{eq:a_phase}
\hat  {\mathcal P_k}\hat a\hat {\mathcal P_k}\simeq b_k\hat Z_3,
\end{equation}
where $\hat {\mathcal P_k}=\sum_{j=0}^2|W_{k,j}\rangle\langle W_{k,j}|$ is the projector onto the $k$th triplet. Within this approximation, a single-photon loss event that leaves the system within the triplet acts as a logical phase error.

Alternatively, one can encode the qutrit in the three symmetry-sector eigenstates, $|s\rangle_L\equiv |E_{k,s}\rangle$, with $s=0,1,2$, as in the cat-state encoding investigated in Refs.~\cite{kwon2026catqutrit,bruno2026threephoton}. Since the Wannier and symmetry-sector bases are related by a discrete Fourier transform, the roles of the shift and phase operators are interchanged. In the symmetry-sector encoding, the evolution over one transfer time implements $\hat Z_3$ or $\hat Z_3^\dagger$, while single-photon loss lowers the symmetry-sector index by one (modulo three), acting approximately as $\hat X_3^\dagger$ within the triplet. Thus, the same physical processes give rise to different logical operations depending on the choice of encoding.

\section{Effect of the higher order term}
\label{app:higher_order}

In this appendix, we analyze how the higher-order driving term in Eq.~(\ref{eq:corrected_hamil}) modifies the three-photon couplings, the classical phase-space structure, and the properties of the states localized in the wells.

In units of $K$, the Hamiltonian is 
\begin{equation}
\frac{\hat{H}_{\varepsilon}}{K} = -\delta\,\ad\ac + \hat a^{\dagger 2}\ac^{2} - \xi_3\left[\hat a^{\dagger 3} + \ac^{3} + \varepsilon\left(\hat a^{\dagger 4}\ac + \ad\ac^{4}\right)\right],
\label{eq:quan_higher}
\end{equation}
and the driving term can be written as
\begin{equation}
-\xi_3\left[\hat a^{\dagger 3}\left(1+\varepsilon\hat n\right)+\left(1+\varepsilon\hat n\right)\ac^{3}\right].
\label{eq:drive_higher}
\end{equation}

The higher-order term leaves the diagonal matrix elements of $\hat H_\varepsilon$ in the Fock basis unchanged and preserves the $\mathbb Z_3$ symmetry, but rescales the three-photon couplings,
\begin{equation}
\langle n+3|\hat H_\varepsilon/K|n\rangle=-\xi_3\,(1+\varepsilon n)\sqrt{(n+1)(n+2)(n+3)} .
\label{eq:CouplingEps}
\end{equation}
For $\varepsilon<0$, the factor $|1 +\varepsilon n|$ reduces the magnitude of this matrix element in the low-photon-number regime relevant to the states localized in the wells. At sufficiently large photon numbers, however, the off-diagonal matrix elements of the higher-order term grow as $n^{5/2}$ and dominate over the diagonal matrix elements of the Kerr term, which grow as $n^2$. As a result, the Hamiltonian is unbounded from below for any nonzero $\varepsilon$.

This unboundedness has implications for the numerical diagonalization of $\hat H_\varepsilon$. As the Fock-space cutoff increases, eigenstates associated with large photon numbers and increasingly negative energies enter the numerical spectrum. For the parameters considered here, $\varepsilon=-0.05$ and $\xi_3=0.822$, eigenstates with energies below those of the triplets of interest appear for Fock-space cutoffs $N_c\gtrsim200$. Special care is therefore required when choosing the Fock-space cutoff.

To understand how the higher-order correction affects the three phase-space wells, we examine the corresponding classical Hamiltonian. Using the same dimensionless quadratures as in Appendix~\ref{App:SemiclassicalScaling}, we obtain
\begin{equation}
    \label{eq:class_higher}
    \begin{split}
    \frac{H_{cl}}{K} = -\frac{\delta}{2}(q^2+p^2) +\frac{1}{4}(q^2+p^2)^2 - \\
    \frac{\xi_3}{\sqrt{2}}(q^3-3qp^2)\left[1+ \frac{\varepsilon}{2}(q^2+p^2)\right]
    \end{split}
\end{equation}
Despite the unboundedness of the corrected Hamiltonian, the three symmetry-related wells persist for the parameters considered here, although their minima are now local rather than global minima.

\begin{figure}[h]
    \centering
\includegraphics[width=0.45\textwidth]{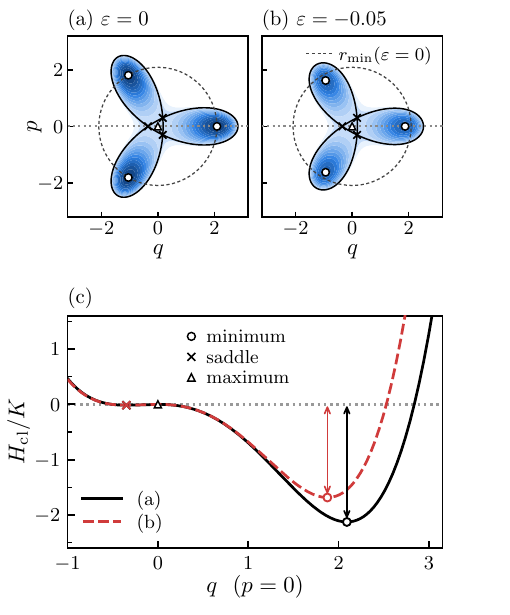}
    \caption{Classical phase-space structure of $H_{\rm cl}/K$ for $\xi_3=0.822$, $M=1.4033$, with (a) $\varepsilon=0$ and (b) $\varepsilon=-0.05$. The black solid lines mark the separatrices, while the circles, crosses, and triangle denote the minima, saddle points, and maximum, respectively. The dashed circle indicates the radial position of the minima, $r_{\min}$, for $\varepsilon=0$, and the horizontal dotted line marks the cut along $p=0$ shown in (c). (c) $H_{\rm cl}/K$ along $p=0$ for $\varepsilon=0$ (black solid line) and $\varepsilon=-0.05$ (red dashed line). The vertical arrows indicate the well depths. }
    \label{fig:phasespace_higher}
\end{figure}

The higher-order driving term also modifies the positions and depths of the three wells. As illustrated in Figs.~\ref{fig:phasespace_higher}(a), where $\varepsilon=0$, and \ref{fig:phasespace_higher}(b), where $\varepsilon=-0.05$, the correction shifts the minima toward the origin. The cut along $p=0$ in Fig.~\ref{fig:phasespace_higher}(c) further shows that the wells become shallower. 

The inward shift of the classical minima suggests a reduction in the mean photon number of the quantum states localized in the wells. To establish this connection, we recall that the classical counterpart of the photon number is
\begin{equation}
n_{\rm cl}=|\alpha|^2=\frac{q^2+p^2}{2} =\frac{r^2}{2}.
\end{equation}
Evaluating this quantity at the classical minima, we obtain
\begin{equation}
n_{\rm cl}^{\min}=\frac{r_{\min}^2}{2},
\end{equation}
where $r_{\min}$ is the radial position of the minima. In Figs.~\ref{fig:phasespace_higher}(a)-(b), the dashed circle corresponds to $r_{\min}$ for $\varepsilon=0$. The displacement of the minima toward the origin therefore leads to a smaller classical value of the photon number.

\begin{figure}[h]
\includegraphics[width=0.8\linewidth]{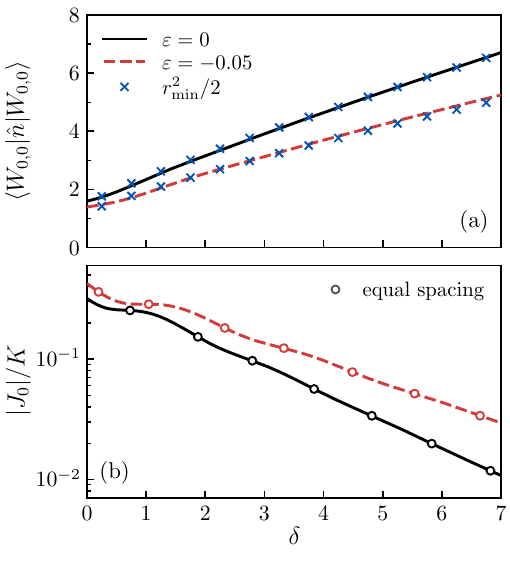}
    \caption{(a) Mean photon number of the Wannier state $|W_{0,0}\rangle$ and (b) magnitude of the tunneling amplitude $|J_0|/K$ of the lowest triplet as functions of the detuning $\delta$ for $\xi_3=0.822$, with $\varepsilon=0$ (black solid lines) and $\varepsilon=-0.05$ (red dashed lines). The blue crosses in (a) show the classical values $r_{\min}^2/2$, where $r_{\min}$ is the radial position of the minima of the classical Hamiltonian. The open circles in (b) mark the detunings at which the three energy levels of the lowest triplet are equally spaced.
    }
    \label{fig:nbar_higher}
\end{figure}

To compare with the quantum results, we compute the mean photon number $\bar n=\langle W_{0,j}|\hat n|W_{0,j}\rangle$ of the Wannier states of the lowest triplet. Due to the $\mathbb Z_3$ symmetry, $\bar n$ is independent of $j$. Figure~\ref{fig:nbar_higher}(a) shows $\bar n$ as a function of detuning for $\varepsilon=0$ (black solid line) and $\varepsilon=-0.05$ (red dashed line), together with the corresponding classical values $r_{\min}^2/2$ (blue crosses). The higher-order correction reduces the mean photon number throughout the range of detunings investigated. The close agreement between the quantum and classical results indicates that this reduction originates from the inward shift of the classical minima.

Figure~\ref{fig:nbar_higher}(b) shows the magnitude of the tunneling amplitude $|J_0|$ as a function of detuning for $\varepsilon=0$ (black solid line) and $\varepsilon=-0.05$ (red dashed line). Although $|J_0|$ decreases with increasing detuning in both cases, the higher-order correction enhances tunneling between the wells, consistent with the reduction in their separation and depth. The open circles indicate the detunings at which the three energy levels of the triplet are equally spaced, demonstrating that the equal-spacing configurations persist in the presence of the higher-order correction, although their locations shift.

At the corresponding equal-spacing points, the larger tunneling amplitude in the presence of the higher-order correction results in a shorter transfer time, $T_0=2\pi/(3\sqrt{3}|J_0|)$. The smaller mean photon number reduces the rate of photon loss, while the shorter transfer time reduces the time over which photon loss can occur. This is consistent with our analytical expression $1-F(T_0)\simeq 4\kappa\bar n T_0/9$, shown in the main text, and explains the improved transfer fidelity observed in Fig.~\ref{fig3}.

Finally, we note that the factorization of the Hamiltonian introduced for $\varepsilon=0$ can be extended to include the higher-order driving term. Defining $\hat A_\varepsilon=\hat a^2-\xi_3\hat a^\dagger(1+\varepsilon\hat n)$, we obtain
\begin{equation}
\begin{split}
\frac{\hat H_\varepsilon}{K}
={}&\hat A_\varepsilon^\dagger\hat A_\varepsilon
-M\hat n-\xi_3^2\\
&-\xi_3^2\hat n(\hat n+1)
(2\varepsilon+\varepsilon^2\hat n),
\end{split}
\label{eq:factorization_higher}
\end{equation}
where we keep the definition $M=\delta+\xi_3^2$, as in the uncorrected Hamiltonian.

In contrast to the factorization for $\varepsilon=0$, the terms outside the product $\hat A_\varepsilon^\dagger\hat A_\varepsilon$ are no longer linear in $\hat n$. The additional quadratic and cubic terms cannot be absorbed into a redefinition of $M$. Thus, although the factorization can be generalized to include the higher-order driving term, the simple structure of the factorized Hamiltonian for $\varepsilon=0$ is lost.

\section{Squeezing parameter}
\label{app:squeezing}

The coherent and squeezed initial states of Eqs.~(\ref{eq:coherent}) and (\ref{eq:squeezed_initial}) are constructed from the classical Hamiltonian, Eq.~(\ref{eq:class_higher}). The minimum of well
$0$ lies at $(q,p)=(q_{\min},0)$. 

We expand $H_{\rm cl}$ to second order in $\delta q=q-q_{\min}$ and $\delta p=p$. Since $H_{\rm cl}$ is even in $p$ and $\partial_q H_{\rm cl}$ vanishes at the minimum, the linear terms and the
cross term vanish, and

\begin{equation}
\frac{H_{\rm cl}}{K}\simeq\frac{H_{\rm cl}(q_{\min},0)}{K}+\frac12h_q\,\delta q^{2}+\frac12h_p\,\delta p^{2},
\label{eq:Hquad}
\end{equation}
with the curvatures
\begin{align}
h_q&=-\delta+3q_{\min}^{2}-3\sqrt2\,\xi_3q_{\min}-5\sqrt2\,\xi_3\varepsilon q_{\min}^{3},\\
h_p&=-\delta+q_{\min}^{2}+3\sqrt2\,\xi_3q_{\min}+\sqrt2\,\xi_3\varepsilon q_{\min}^{3}.
\end{align}
To find the ground state of Eq.~(\ref{eq:Hquad}), we rescale the quadratures as
\begin{equation}
x=\lambda\,\delta q,\qquad y=\frac{\delta p}{\lambda},
\label{eq:rescaling}
\end{equation}
which preserves their commutation relation. The quadratic part of Eq.~(\ref{eq:Hquad}) becomes
\begin{equation}
\frac12\frac{h_q}{\lambda^{2}}\,x^{2}+\frac12\,h_p\lambda^{2}\,y^{2}.
\label{eq:Hrescaled}
\end{equation}
We choose $\lambda$ such that the two coefficients are equal, $h_q/\lambda^{2}=h_p\lambda^{2}$, i.e., 
\begin{equation}
\lambda=\left(\frac{h_q}{h_p}\right)^{1/4}.
\label{eq:lambda}
\end{equation}
Equation~(\ref{eq:Hrescaled}) is then the Hamiltonian of a harmonic oscillator, whose ground state has $\langle x^{2}\rangle=\langle y^{2}\rangle=1/2$. In terms of the original quadratures,
$\langle\delta q^{2}\rangle=1/(2\lambda^{2})$ and $\langle\delta p^{2}\rangle=\lambda^{2}/2$, so the ground state is a squeezed state. 
Writing $\lambda=e^{\zeta_0}$, these are the variances of the displaced squeezed vacuum of Eq.~(\ref{eq:squeezed_initial}), $\langle\delta q^{2}\rangle=e^{-2\zeta_0}/2$ and $\langle\delta
p^{2}\rangle=e^{2\zeta_0}/2$, with $\alpha_0=q_{\min}/\sqrt2$ and real squeezing parameter
\begin{equation}
\zeta_0=\frac14\ln\frac{h_q}{h_p} .
\label{eq:zeta0}
\end{equation}
This is equivalent to the construction of Ref.~\cite{bruno2026threephoton}, which expands the Hamiltonian in the displaced frame to second order in the creation and annihilation operators. The
higher-order term enters through the dependence of $q_{\min}$ on $\varepsilon$ and in the curvatures. The resulting values of $|\alpha_0|$ and $\zeta_0$ used in Figs.~\ref{fig3}(a) and \ref{fig3}(b) are
listed in Table~\ref{tab:initial_states}.

\begin{table}[h]
\caption{Parameters of the initial states used in Fig.~\ref{fig3}.  Displacement $|\alpha_0|$ and squeezing parameter $\zeta_0$ of the coherent and squeezed states, for $\xi_3=0.822$.}
\label{tab:initial_states}
\begin{ruledtabular}
\begin{tabular}{lcccc}
& $\varepsilon$ & $M$ & $|\alpha_0|$ & $\zeta_0$ \\
\colrule\noalign{\vskip 3pt}
(a) & $0$ & $1.4033$ & $1.479$ & $-0.191$  \\
(b) & $-0.05$ & $1.7190$ & $1.403$ & $-0.106$  \\
\end{tabular}
\end{ruledtabular}
\end{table}


\section{Perturbative derivation of the transfer fidelity}
\label{app:fidelity}

We derive the leading correction to the transfer fidelity
due to weak single-photon loss, following the perturbative
approach of Ref.~\cite{abad2022universal}. We consider the
ideal 3KPO Hamiltonian ($\varepsilon=0$), with dissipative
dynamics governed by the Lindblad master equation
\begin{equation}
\frac{d\hat\rho}{dt}
=-{i}[\hat H,\hat\rho]
+\kappa\mathcal D[\hat a]\hat\rho,
\label{eq:app_master}
\end{equation}
where
\begin{equation}
\mathcal D[\hat a]\hat\rho
=\hat a\hat\rho\hat a^\dagger
-\frac{1}{2}\{\hat a^\dagger\hat a,\hat\rho\}.
\label{eq:app_dissipator}
\end{equation}

The system is initialized in the Wannier state
$\hat\rho(0)=|W_{0,0}\rangle\langle W_{0,0}|$.
In the absence of dissipation, the state evolves as
\begin{equation}
|\Psi_0(t)\rangle
=\hat U(t)|W_{0,0}\rangle,
\qquad
\hat U(t)=e^{-i\hat Ht}.
\end{equation}
At the point of equally spaced eigenvalues in the triplet $k=0$, the ideal
evolution produces perfect clockwise transfer, so
\begin{equation}
|\Psi_0(T_0)\rangle
=e^{i\gamma_0}|W_{0,2}\rangle,
\end{equation}
where $T_0$ is the transfer time defined in
Eq.~\eqref{Eq:T0} and $\gamma_0$ is an overall phase. The transfer fidelity is therefore
\begin{eqnarray}
F(T_0) &=&\langle W_{0,2}|\hat\rho(T_0)|W_{0,2}\rangle \nonumber \\
&=&\langle\Psi_0(T_0)|\hat\rho(T_0)
|\Psi_0(T_0)\rangle.
\label{eq:app_fidelity}
\end{eqnarray}

For weak dissipation, we expand the density matrix
to first order in $\kappa$,
\begin{equation}
\hat\rho(t)
=\hat\rho_0(t)+\hat\rho_1(t)+O(\kappa^2),
\end{equation}
where
\begin{equation}
\hat\rho_0(t)
=|\Psi_0(t)\rangle\langle\Psi_0(t)|
\end{equation}
is the loss-free density matrix and $\hat\rho_1(t)$
is the first-order correction. Integrating the master
equation perturbatively gives
\begin{equation}
\begin{aligned}
\hat\rho_1(T_0)
=\kappa\int_0^{T_0}dt\,
&\hat U(T_0-t)
\mathcal D[\hat a]\hat\rho_0(t)\hat U^\dagger(T_0-t).
\end{aligned}
\label{eq:app_rho1}
\end{equation}
Substituting this expression into
Eq.~\eqref{eq:app_fidelity}, and using
$\hat U^\dagger(T_0-t)|\Psi_0(T_0)\rangle
=|\Psi_0(t)\rangle$, we obtain
\begin{equation}
\begin{aligned}
F(T_0)=1+\kappa\int_0^{T_0}dt\,
\langle\Psi_0(t)|
\mathcal D[\hat a]\hat\rho_0(t)
|\Psi_0(t)\rangle
+O(\kappa^2).
\end{aligned}
\label{eq:app_fidelity_first}
\end{equation}

Using the definition of the dissipator and the fact
that $\hat\rho_0(t)$ is a pure-state density matrix,
we find
\begin{equation}
\begin{aligned}
&\langle\Psi_0(t)|
\mathcal D[\hat a]\hat\rho_0(t)
|\Psi_0(t)\rangle\\
&\qquad=
|\langle\hat a\rangle_0(t)|^2
-\langle\hat a^\dagger\hat a\rangle_0(t),
\end{aligned}
\end{equation}
where
$\langle\hat O\rangle_0(t)
=\langle\Psi_0(t)|\hat O|\Psi_0(t)\rangle$.
Defining $\hat n=\hat a^\dagger\hat a$, we finally obtain
\begin{equation}
1-F(T_0)
=\kappa\int_0^{T_0}dt\,
\left[
\langle\hat n\rangle_0(t)
-|\langle\hat a\rangle_0(t)|^2
\right]
+O(\kappa^2).
\label{eq:app_fidelity_loss}
\end{equation}

The integrand measures fluctuations of the annihilation operator in the quantum state evolving in the absence of dissipation. Indeed, defining
$\Delta\hat a(t)=\hat a-\langle\hat a\rangle_0(t)$,
we have
\begin{equation}
\begin{aligned}
&\langle\hat n\rangle_0(t)
-|\langle\hat a\rangle_0(t)|^2\\
&\qquad=
\langle\Delta\hat a^\dagger(t)
\Delta\hat a(t)\rangle_0 = \left\|\Delta\hat a(t)|\Psi_0(t)\rangle\right\|^2
\geq 0.
\end{aligned}
\label{eq:app_fluctuations}
\end{equation}
This quantity measures how strongly photon loss changes the evolving state. It vanishes when the instantaneous state
is an eigenstate of $\hat a$, as is the case for a
coherent state. 

Equation~\eqref{eq:app_fidelity_loss} shows that the leading sensitivity of the transfer fidelity to single-photon loss is determined by the accumulated fluctuations of the annihilation operator during the loss-free unitary evolution. In the 3KPO, the transfer involves coherent superpositions of Wannier states localized in different phase-space wells. Photon loss can disturb these superpositions and degrade the interference required for perfect chiral circulation.

To obtain an analytical estimate, we project the annihilation operator onto the lowest triplet. For Wannier states sufficiently localized around the three phase-space wells, Eq.~(\ref{eq:a_phase}) in Appendix~\ref{app:gate} gives $\hat{\mathcal P}_0\hat a|W_{0,j}\rangle\simeq b_0\omega^j|W_{0,j}\rangle$, with $b_0=\langle W_{0,0}|\hat a|W_{0,0}\rangle$. Assuming further that the localized Wannier states behave approximately as coherent states, we take $|b_0|^2\simeq\bar n$, where $\bar n=\langle W_{0,0}|\hat n|W_{0,0}\rangle$. Since $\hat n$ conserves the symmetry sector, and the free evolution only adds a phase to each energy eigenstate in $|\Psi_0(t)\rangle=e^{-i\hat Ht}|W_{0,0}\rangle$, we have $\langle\hat  n\rangle_0(t)=\bar n$ at all times.

Defining the loss-free populations as
\begin{equation}
P_{0,j}^{(0)}(t) = |\langle W_{0,j}|\Psi_0(t)\rangle|^2,
\end{equation}
we obtain
\begin{equation}
\label{eq:loss_integrand}
\begin{aligned}
&\langle\hat n\rangle_0(t)
-|\langle\hat a\rangle_0(t)|^2\\
&\quad\simeq 3\bar n\left[
P_{0,0}^{(0)}(t)P_{0,1}^{(0)}(t)
+P_{0,1}^{(0)}(t)P_{0,2}^{(0)}(t)
+P_{0,2}^{(0)}(t)P_{0,0}^{(0)}(t)
\right]. 
\end{aligned}
\end{equation}
This expression vanishes when the loss-free evolving state $|\Psi_0(t)\rangle$ is localized in a single well. When $|\Psi_0(t)\rangle$ is a superposition of Wannier states localized in different wells, photon loss changes their relative phases, degrading the interference required for perfect transfer.

At the point of equally spaced eigenvalues, 
\[
\langle\hat n\rangle_0(t)
-|\langle\hat a\rangle_0(t)|^2
\simeq
\frac{4\bar n}{9}
\left[1-\cos\left({3\Delta E_0t}\right)\right] ,
\]
and the integration over one transfer step in Eq.~(\ref{eq:fidelity_loss}) gives
\begin{equation}
\label{eq:fidelity_approx}
F(T_0)\simeq1-\frac49\kappa\bar n T_0,
\qquad \kappa\bar n T_0\ll1.
\end{equation}
The condition $\kappa\bar n T_0\ll1$ ensures the validity of the first-order perturbative expansion in the photon-loss rate. The equation above shows that the leading reduction in transfer fidelity is determined by the loss rate, mean photon number, and transfer time. Since 
$T_0=2\pi/(3\sqrt{3}|J_0|)$, for a fixed loss coefficient $\kappa$, higher transfer fidelities can be achieved by selecting Hamiltonian parameters that minimize the ratio 
$\bar n/|J_0|$ while maintaining equally spaced energy levels.


%



\begin{thebibliography}{45}%
\makeatletter
\providecommand \@ifxundefined [1]{%
 \@ifx{#1\undefined}
}%
\providecommand \@ifnum [1]{%
 \ifnum #1\expandafter \@firstoftwo
 \else \expandafter \@secondoftwo
 \fi
}%
\providecommand \@ifx [1]{%
 \ifx #1\expandafter \@firstoftwo
 \else \expandafter \@secondoftwo
 \fi
}%
\providecommand \natexlab [1]{#1}%
\providecommand \enquote  [1]{``#1''}%
\providecommand \bibnamefont  [1]{#1}%
\providecommand \bibfnamefont [1]{#1}%
\providecommand \citenamefont [1]{#1}%
\providecommand \href@noop [0]{\@secondoftwo}%
\providecommand \href [0]{\begingroup \@sanitize@url \@href}%
\providecommand \@href[1]{\@@startlink{#1}\@@href}%
\providecommand \@@href[1]{\endgroup#1\@@endlink}%
\providecommand \@sanitize@url [0]{\catcode `\\12\catcode `\$12\catcode
  `\&12\catcode `\#12\catcode `\^12\catcode `\_12\catcode `\%12\relax}%
\providecommand \@@startlink[1]{}%
\providecommand \@@endlink[0]{}%
\providecommand \url  [0]{\begingroup\@sanitize@url \@url }%
\providecommand \@url [1]{\endgroup\@href {#1}{\urlprefix }}%
\providecommand \urlprefix  [0]{URL }%
\providecommand \Eprint [0]{\href }%
\providecommand \doibase [0]{https://doi.org/}%
\providecommand \selectlanguage [0]{\@gobble}%
\providecommand \bibinfo  [0]{\@secondoftwo}%
\providecommand \bibfield  [0]{\@secondoftwo}%
\providecommand \translation [1]{[#1]}%
\providecommand \BibitemOpen [0]{}%
\providecommand \bibitemStop [0]{}%
\providecommand \bibitemNoStop [0]{.\EOS\space}%
\providecommand \EOS [0]{\spacefactor3000\relax}%
\providecommand \BibitemShut  [1]{\csname bibitem#1\endcsname}%
\let\auto@bib@innerbib\@empty
\bibitem [{\citenamefont {Bose}(2003)}]{bose2003spinchain}%
  \BibitemOpen
  \bibfield  {author} {\bibinfo {author} {\bibfnamefont {S.}~\bibnamefont
  {Bose}},\ }\bibfield  {title} {\bibinfo {title} {Quantum communication
  through an unmodulated spin chain},\ }\href
  {https://doi.org/10.1103/PhysRevLett.91.207901} {\bibfield  {journal}
  {\bibinfo  {journal} {Phys. Rev. Lett.}\ }\textbf {\bibinfo {volume} {91}},\
  \bibinfo {pages} {207901} (\bibinfo {year} {2003})}\BibitemShut {NoStop}%
\bibitem [{\citenamefont {Christandl}\ \emph {et~al.}(2004)\citenamefont
  {Christandl}, \citenamefont {Datta}, \citenamefont {Ekert},\ and\
  \citenamefont {Landahl}}]{christandl2004pst}%
  \BibitemOpen
  \bibfield  {author} {\bibinfo {author} {\bibfnamefont {M.}~\bibnamefont
  {Christandl}}, \bibinfo {author} {\bibfnamefont {N.}~\bibnamefont {Datta}},
  \bibinfo {author} {\bibfnamefont {A.}~\bibnamefont {Ekert}},\ and\ \bibinfo
  {author} {\bibfnamefont {A.~J.}\ \bibnamefont {Landahl}},\ }\bibfield
  {title} {\bibinfo {title} {Perfect state transfer in quantum spin networks},\
  }\href {https://doi.org/10.1103/PhysRevLett.92.187902} {\bibfield  {journal}
  {\bibinfo  {journal} {Phys. Rev. Lett.}\ }\textbf {\bibinfo {volume} {92}},\
  \bibinfo {pages} {187902} (\bibinfo {year} {2004})}\BibitemShut {NoStop}%
\bibitem [{\citenamefont {Zimbor{\'a}s}\ \emph {et~al.}(2013)\citenamefont
  {Zimbor{\'a}s}, \citenamefont {Faccin}, \citenamefont {K{\'a}d{\'a}r},
  \citenamefont {Whitfield}, \citenamefont {Lanyon},\ and\ \citenamefont
  {Biamonte}}]{zimboras2013chiral}%
  \BibitemOpen
  \bibfield  {author} {\bibinfo {author} {\bibfnamefont {Z.}~\bibnamefont
  {Zimbor{\'a}s}}, \bibinfo {author} {\bibfnamefont {M.}~\bibnamefont
  {Faccin}}, \bibinfo {author} {\bibfnamefont {Z.}~\bibnamefont
  {K{\'a}d{\'a}r}}, \bibinfo {author} {\bibfnamefont {J.~D.}\ \bibnamefont
  {Whitfield}}, \bibinfo {author} {\bibfnamefont {B.~P.}\ \bibnamefont
  {Lanyon}},\ and\ \bibinfo {author} {\bibfnamefont {J.}~\bibnamefont
  {Biamonte}},\ }\bibfield  {title} {\bibinfo {title} {Quantum transport
  enhancement by time-reversal symmetry breaking},\ }\href
  {https://doi.org/10.1038/srep02361} {\bibfield  {journal} {\bibinfo
  {journal} {Sci. Rep.}\ }\textbf {\bibinfo {volume} {3}},\ \bibinfo {pages}
  {2361} (\bibinfo {year} {2013})}\BibitemShut {NoStop}%
\bibitem [{\citenamefont {Lu}\ \emph {et~al.}(2016)\citenamefont {Lu},
  \citenamefont {Biamonte}, \citenamefont {Li}, \citenamefont {Li},
  \citenamefont {Johnson}, \citenamefont {Bergholm}, \citenamefont {Faccin},
  \citenamefont {Zimbor{\'a}s}, \citenamefont {Laflamme}, \citenamefont
  {Baugh},\ and\ \citenamefont {Lloyd}}]{lu2016chiral}%
  \BibitemOpen
  \bibfield  {author} {\bibinfo {author} {\bibfnamefont {D.}~\bibnamefont
  {Lu}}, \bibinfo {author} {\bibfnamefont {J.~D.}\ \bibnamefont {Biamonte}},
  \bibinfo {author} {\bibfnamefont {J.}~\bibnamefont {Li}}, \bibinfo {author}
  {\bibfnamefont {H.}~\bibnamefont {Li}}, \bibinfo {author} {\bibfnamefont
  {T.~H.}\ \bibnamefont {Johnson}}, \bibinfo {author} {\bibfnamefont
  {V.}~\bibnamefont {Bergholm}}, \bibinfo {author} {\bibfnamefont
  {M.}~\bibnamefont {Faccin}}, \bibinfo {author} {\bibfnamefont
  {Z.}~\bibnamefont {Zimbor{\'a}s}}, \bibinfo {author} {\bibfnamefont
  {R.}~\bibnamefont {Laflamme}}, \bibinfo {author} {\bibfnamefont
  {J.}~\bibnamefont {Baugh}},\ and\ \bibinfo {author} {\bibfnamefont
  {S.}~\bibnamefont {Lloyd}},\ }\bibfield  {title} {\bibinfo {title} {{Chiral
  quantum walks}},\ }\href {https://doi.org/10.1103/PhysRevA.93.042302}
  {\bibfield  {journal} {\bibinfo  {journal} {Phys. Rev. A}\ }\textbf {\bibinfo
  {volume} {93}},\ \bibinfo {pages} {042302} (\bibinfo {year}
  {2016})}\BibitemShut {NoStop}%
\bibitem [{\citenamefont {Atala}\ \emph {et~al.}(2014)\citenamefont {Atala},
  \citenamefont {Aidelsburger}, \citenamefont {Lohse}, \citenamefont
  {Barreiro}, \citenamefont {Paredes},\ and\ \citenamefont
  {Bloch}}]{Atala2014}%
  \BibitemOpen
  \bibfield  {author} {\bibinfo {author} {\bibfnamefont {M.}~\bibnamefont
  {Atala}}, \bibinfo {author} {\bibfnamefont {M.}~\bibnamefont {Aidelsburger}},
  \bibinfo {author} {\bibfnamefont {M.}~\bibnamefont {Lohse}}, \bibinfo
  {author} {\bibfnamefont {J.~T.}\ \bibnamefont {Barreiro}}, \bibinfo {author}
  {\bibfnamefont {B.}~\bibnamefont {Paredes}},\ and\ \bibinfo {author}
  {\bibfnamefont {I.}~\bibnamefont {Bloch}},\ }\bibfield  {title} {\bibinfo
  {title} {Observation of chiral currents with ultracold atoms in bosonic
  ladders},\ }\href {https://doi.org/10.1038/nphys2998} {\bibfield  {journal}
  {\bibinfo  {journal} {Nat. Phys.}\ }\textbf {\bibinfo {volume} {10}},\
  \bibinfo {pages} {588} (\bibinfo {year} {2014})}\BibitemShut {NoStop}%
\bibitem [{\citenamefont {An}\ \emph {et~al.}(2017)\citenamefont {An},
  \citenamefont {Meier},\ and\ \citenamefont {Gadway}}]{An2017}%
  \BibitemOpen
  \bibfield  {author} {\bibinfo {author} {\bibfnamefont {F.~A.}\ \bibnamefont
  {An}}, \bibinfo {author} {\bibfnamefont {E.~J.}\ \bibnamefont {Meier}},\ and\
  \bibinfo {author} {\bibfnamefont {B.}~\bibnamefont {Gadway}},\ }\bibfield
  {title} {\bibinfo {title} {Direct observation of chiral currents and magnetic
  reflection in atomic flux lattices},\ }\href
  {https://doi.org/10.1126/sciadv.1602685} {\bibfield  {journal} {\bibinfo
  {journal} {Sci. Adv.}\ }\textbf {\bibinfo {volume} {3}},\ \bibinfo {pages}
  {e1602685} (\bibinfo {year} {2017})}\BibitemShut {NoStop}%
\bibitem [{\citenamefont {Hafezi}\ \emph {et~al.}(2013)\citenamefont {Hafezi},
  \citenamefont {Mittal}, \citenamefont {Fan}, \citenamefont {Migdall},\ and\
  \citenamefont {Taylor}}]{Hafezi2013}%
  \BibitemOpen
  \bibfield  {author} {\bibinfo {author} {\bibfnamefont {M.}~\bibnamefont
  {Hafezi}}, \bibinfo {author} {\bibfnamefont {S.}~\bibnamefont {Mittal}},
  \bibinfo {author} {\bibfnamefont {J.}~\bibnamefont {Fan}}, \bibinfo {author}
  {\bibfnamefont {A.}~\bibnamefont {Migdall}},\ and\ \bibinfo {author}
  {\bibfnamefont {J.~M.}\ \bibnamefont {Taylor}},\ }\bibfield  {title}
  {\bibinfo {title} {Imaging topological edge states in silicon photonics},\
  }\href {https://doi.org/10.1038/nphoton.2013.274} {\bibfield  {journal}
  {\bibinfo  {journal} {Nat. Photonics}\ }\textbf {\bibinfo {volume} {7}},\
  \bibinfo {pages} {1001} (\bibinfo {year} {2013})}\BibitemShut {NoStop}%
\bibitem [{\citenamefont {Feng}\ \emph {et~al.}(2025)\citenamefont {Feng},
  \citenamefont {Wei}, \citenamefont {Zhang}, \citenamefont {Li}, \citenamefont
  {Zhang},\ and\ \citenamefont {Yang}}]{feng2025routing}%
  \BibitemOpen
  \bibfield  {author} {\bibinfo {author} {\bibfnamefont {W.}~\bibnamefont
  {Feng}}, \bibinfo {author} {\bibfnamefont {Z.}~\bibnamefont {Wei}}, \bibinfo
  {author} {\bibfnamefont {G.-Q.}\ \bibnamefont {Zhang}}, \bibinfo {author}
  {\bibfnamefont {J.-Y.}\ \bibnamefont {Li}}, \bibinfo {author} {\bibfnamefont
  {J.-X.}\ \bibnamefont {Zhang}},\ and\ \bibinfo {author} {\bibfnamefont
  {C.-P.}\ \bibnamefont {Yang}},\ }\bibfield  {title} {\bibinfo {title}
  {Quantum routing based on chiral state transfer in arbitrary {$N$}-node
  networks},\ }\href {https://doi.org/10.1103/PhysRevA.111.042423} {\bibfield
  {journal} {\bibinfo  {journal} {Phys. Rev. A}\ }\textbf {\bibinfo {volume}
  {111}},\ \bibinfo {pages} {042423} (\bibinfo {year} {2025})}\BibitemShut
  {NoStop}%
\bibitem [{\citenamefont {Koch}\ \emph {et~al.}(2010)\citenamefont {Koch},
  \citenamefont {Houck}, \citenamefont {Hur},\ and\ \citenamefont
  {Girvin}}]{koch2010timereversal}%
  \BibitemOpen
  \bibfield  {author} {\bibinfo {author} {\bibfnamefont {J.}~\bibnamefont
  {Koch}}, \bibinfo {author} {\bibfnamefont {A.~A.}\ \bibnamefont {Houck}},
  \bibinfo {author} {\bibfnamefont {K.~L.}\ \bibnamefont {Hur}},\ and\ \bibinfo
  {author} {\bibfnamefont {S.~M.}\ \bibnamefont {Girvin}},\ }\bibfield  {title}
  {\bibinfo {title} {{Time-reversal-symmetry breaking in circuit-QED-based
  photon lattices}},\ }\href {https://doi.org/10.1103/PhysRevA.82.043811}
  {\bibfield  {journal} {\bibinfo  {journal} {Phys. Rev. A}\ }\textbf {\bibinfo
  {volume} {82}},\ \bibinfo {pages} {043811} (\bibinfo {year}
  {2010})}\BibitemShut {NoStop}%
\bibitem [{\citenamefont {Liu}\ and\ \citenamefont
  {Zhou}(2015)}]{liu2015quantum}%
  \BibitemOpen
  \bibfield  {author} {\bibinfo {author} {\bibfnamefont {Y.}~\bibnamefont
  {Liu}}\ and\ \bibinfo {author} {\bibfnamefont {D.~L.}\ \bibnamefont {Zhou}},\
  }\bibfield  {title} {\bibinfo {title} {{Quantum state transfer along a ring
  with time-reversal asymmetry}},\ }\href
  {https://doi.org/10.1103/PhysRevA.91.052318} {\bibfield  {journal} {\bibinfo
  {journal} {Phys. Rev. A}\ }\textbf {\bibinfo {volume} {91}},\ \bibinfo
  {pages} {052318} (\bibinfo {year} {2015})}\BibitemShut {NoStop}%
\bibitem [{\citenamefont {Palaiodimopoulos}\ \emph {et~al.}(2024)\citenamefont
  {Palaiodimopoulos}, \citenamefont {Ohler}, \citenamefont {Fleischhauer},\
  and\ \citenamefont {Petrosyan}}]{palaiodimopoulos2024chiral}%
  \BibitemOpen
  \bibfield  {author} {\bibinfo {author} {\bibfnamefont {N.~E.}\ \bibnamefont
  {Palaiodimopoulos}}, \bibinfo {author} {\bibfnamefont {S.}~\bibnamefont
  {Ohler}}, \bibinfo {author} {\bibfnamefont {M.}~\bibnamefont
  {Fleischhauer}},\ and\ \bibinfo {author} {\bibfnamefont {D.}~\bibnamefont
  {Petrosyan}},\ }\bibfield  {title} {\bibinfo {title} {{Chiral quantum router
  with Rydberg atoms}},\ }\href {https://doi.org/10.1103/physreva.109.032622}
  {\bibfield  {journal} {\bibinfo  {journal} {Phys. Rev. A}\ }\textbf {\bibinfo
  {volume} {109}},\ \bibinfo {pages} {032622} (\bibinfo {year}
  {2024})}\BibitemShut {NoStop}%
\bibitem [{\citenamefont {Guo}\ \emph {et~al.}(2026)\citenamefont {Guo},
  \citenamefont {Wu}, \citenamefont {Zhou}, \citenamefont {Chen},\ and\
  \citenamefont {Luo}}]{guo2026chiral}%
  \BibitemOpen
  \bibfield  {author} {\bibinfo {author} {\bibfnamefont {C.}~\bibnamefont
  {Guo}}, \bibinfo {author} {\bibfnamefont {H.}~\bibnamefont {Wu}}, \bibinfo
  {author} {\bibfnamefont {Z.}~\bibnamefont {Zhou}}, \bibinfo {author}
  {\bibfnamefont {A.-X.}\ \bibnamefont {Chen}},\ and\ \bibinfo {author}
  {\bibfnamefont {X.}~\bibnamefont {Luo}},\ }\bibfield  {title} {\bibinfo
  {title} {Chiral quantum transport with perfect circulation: {F}rom {F}loquet
  engineering to anyonic dynamics},\ }\href {https://doi.org/10.1103/d5m1-6ry5}
  {\bibfield  {journal} {\bibinfo  {journal} {Phys. Rev. A}\ }\textbf {\bibinfo
  {volume} {114}},\ \bibinfo {pages} {033322} (\bibinfo {year}
  {2026})}\BibitemShut {NoStop}%
\bibitem [{\citenamefont {Roushan}\ \emph {et~al.}(2017)\citenamefont
  {Roushan}, \citenamefont {Neill}, \citenamefont {Megrant}, \citenamefont
  {Chen}, \citenamefont {Babbush}, \citenamefont {Barends}, \citenamefont
  {Campbell}, \citenamefont {Chen}, \citenamefont {Chiaro}, \citenamefont
  {Dunsworth}, \citenamefont {Fowler}, \citenamefont {Jeffrey}, \citenamefont
  {Kelly}, \citenamefont {Lucero}, \citenamefont {Mutus}, \citenamefont
  {O'Malley}, \citenamefont {Neeley}, \citenamefont {Quintana}, \citenamefont
  {Sank}, \citenamefont {Vainsencher}, \citenamefont {Wenner}, \citenamefont
  {White}, \citenamefont {Kapit}, \citenamefont {Neven},\ and\ \citenamefont
  {Martinis}}]{Roushan2017}%
  \BibitemOpen
  \bibfield  {author} {\bibinfo {author} {\bibfnamefont {P.}~\bibnamefont
  {Roushan}}, \bibinfo {author} {\bibfnamefont {C.}~\bibnamefont {Neill}},
  \bibinfo {author} {\bibfnamefont {A.}~\bibnamefont {Megrant}}, \bibinfo
  {author} {\bibfnamefont {Y.}~\bibnamefont {Chen}}, \bibinfo {author}
  {\bibfnamefont {R.}~\bibnamefont {Babbush}}, \bibinfo {author} {\bibfnamefont
  {R.}~\bibnamefont {Barends}}, \bibinfo {author} {\bibfnamefont
  {B.}~\bibnamefont {Campbell}}, \bibinfo {author} {\bibfnamefont
  {Z.}~\bibnamefont {Chen}}, \bibinfo {author} {\bibfnamefont {B.}~\bibnamefont
  {Chiaro}}, \bibinfo {author} {\bibfnamefont {A.}~\bibnamefont {Dunsworth}},
  \bibinfo {author} {\bibfnamefont {A.}~\bibnamefont {Fowler}}, \bibinfo
  {author} {\bibfnamefont {E.}~\bibnamefont {Jeffrey}}, \bibinfo {author}
  {\bibfnamefont {J.}~\bibnamefont {Kelly}}, \bibinfo {author} {\bibfnamefont
  {E.}~\bibnamefont {Lucero}}, \bibinfo {author} {\bibfnamefont
  {J.}~\bibnamefont {Mutus}}, \bibinfo {author} {\bibfnamefont {P.~J.~J.}\
  \bibnamefont {O'Malley}}, \bibinfo {author} {\bibfnamefont {M.}~\bibnamefont
  {Neeley}}, \bibinfo {author} {\bibfnamefont {C.}~\bibnamefont {Quintana}},
  \bibinfo {author} {\bibfnamefont {D.}~\bibnamefont {Sank}}, \bibinfo {author}
  {\bibfnamefont {A.}~\bibnamefont {Vainsencher}}, \bibinfo {author}
  {\bibfnamefont {J.}~\bibnamefont {Wenner}}, \bibinfo {author} {\bibfnamefont
  {T.}~\bibnamefont {White}}, \bibinfo {author} {\bibfnamefont
  {E.}~\bibnamefont {Kapit}}, \bibinfo {author} {\bibfnamefont
  {H.}~\bibnamefont {Neven}},\ and\ \bibinfo {author} {\bibfnamefont
  {J.}~\bibnamefont {Martinis}},\ }\bibfield  {title} {\bibinfo {title} {Chiral
  ground-state currents of interacting photons in a synthetic magnetic field},\
  }\href {https://doi.org/10.1038/nphys3930} {\bibfield  {journal} {\bibinfo
  {journal} {Nat. Phys.}\ }\textbf {\bibinfo {volume} {13}},\ \bibinfo {pages}
  {146} (\bibinfo {year} {2017})}\BibitemShut {NoStop}%
\bibitem [{\citenamefont {Sliwa}\ \emph {et~al.}(2015)\citenamefont {Sliwa},
  \citenamefont {Hatridge}, \citenamefont {Narla}, \citenamefont {Shankar},
  \citenamefont {Frunzio}, \citenamefont {Schoelkopf},\ and\ \citenamefont
  {Devoret}}]{sliwa2015circulator}%
  \BibitemOpen
  \bibfield  {author} {\bibinfo {author} {\bibfnamefont {K.~M.}\ \bibnamefont
  {Sliwa}}, \bibinfo {author} {\bibfnamefont {M.}~\bibnamefont {Hatridge}},
  \bibinfo {author} {\bibfnamefont {A.}~\bibnamefont {Narla}}, \bibinfo
  {author} {\bibfnamefont {S.}~\bibnamefont {Shankar}}, \bibinfo {author}
  {\bibfnamefont {L.}~\bibnamefont {Frunzio}}, \bibinfo {author} {\bibfnamefont
  {R.~J.}\ \bibnamefont {Schoelkopf}},\ and\ \bibinfo {author} {\bibfnamefont
  {M.~H.}\ \bibnamefont {Devoret}},\ }\bibfield  {title} {\bibinfo {title}
  {Reconfigurable {J}osephson circulator/directional amplifier},\ }\href
  {https://doi.org/10.1103/PhysRevX.5.041020} {\bibfield  {journal} {\bibinfo
  {journal} {Phys. Rev. X}\ }\textbf {\bibinfo {volume} {5}},\ \bibinfo {pages}
  {041020} (\bibinfo {year} {2015})}\BibitemShut {NoStop}%
\bibitem [{\citenamefont {Navarathna}\ \emph {et~al.}(2023)\citenamefont
  {Navarathna}, \citenamefont {Le}, \citenamefont {Hamann}, \citenamefont
  {Nguyen}, \citenamefont {Stace},\ and\ \citenamefont
  {Fedorov}}]{Navarathna2023}%
  \BibitemOpen
  \bibfield  {author} {\bibinfo {author} {\bibfnamefont {R.}~\bibnamefont
  {Navarathna}}, \bibinfo {author} {\bibfnamefont {D.~T.}\ \bibnamefont {Le}},
  \bibinfo {author} {\bibfnamefont {A.~R.}\ \bibnamefont {Hamann}}, \bibinfo
  {author} {\bibfnamefont {H.~D.}\ \bibnamefont {Nguyen}}, \bibinfo {author}
  {\bibfnamefont {T.~M.}\ \bibnamefont {Stace}},\ and\ \bibinfo {author}
  {\bibfnamefont {A.}~\bibnamefont {Fedorov}},\ }\bibfield  {title} {\bibinfo
  {title} {Passive superconducting circulator on a chip},\ }\href
  {https://doi.org/10.1103/PhysRevLett.130.037001} {\bibfield  {journal}
  {\bibinfo  {journal} {Phys. Rev. Lett.}\ }\textbf {\bibinfo {volume} {130}},\
  \bibinfo {pages} {037001} (\bibinfo {year} {2023})}\BibitemShut {NoStop}%
\bibitem [{\citenamefont {Velkovsky}\ \emph {et~al.}(2024)\citenamefont
  {Velkovsky}, \citenamefont {Abraham}, \citenamefont {Martello}, \citenamefont
  {Yu}, \citenamefont {Singhal}, \citenamefont {Gonzalez}, \citenamefont
  {Lewis}, \citenamefont {Price}, \citenamefont {Ozawa},\ and\ \citenamefont
  {Gadway}}]{Velkovsky2024}%
  \BibitemOpen
  \bibfield  {author} {\bibinfo {author} {\bibfnamefont {I.}~\bibnamefont
  {Velkovsky}}, \bibinfo {author} {\bibfnamefont {A.}~\bibnamefont {Abraham}},
  \bibinfo {author} {\bibfnamefont {E.}~\bibnamefont {Martello}}, \bibinfo
  {author} {\bibfnamefont {J.}~\bibnamefont {Yu}}, \bibinfo {author}
  {\bibfnamefont {Y.}~\bibnamefont {Singhal}}, \bibinfo {author} {\bibfnamefont
  {A.}~\bibnamefont {Gonzalez}}, \bibinfo {author} {\bibfnamefont
  {D.}~\bibnamefont {Lewis}}, \bibinfo {author} {\bibfnamefont
  {H.}~\bibnamefont {Price}}, \bibinfo {author} {\bibfnamefont
  {T.}~\bibnamefont {Ozawa}},\ and\ \bibinfo {author} {\bibfnamefont
  {B.}~\bibnamefont {Gadway}},\ }\href@noop {} {\bibinfo {title} {Observation
  of chiral solitary waves in a nonlinear {Aharonov-Bohm} ring}} (\bibinfo
  {year} {2024}),\ \Eprint {https://arxiv.org/abs/2406.01732} {arXiv:2406.01732
  [cond-mat.mes-hall]} \BibitemShut {NoStop}%
\bibitem [{\citenamefont {Xue}\ \emph {et~al.}(2008)\citenamefont {Xue},
  \citenamefont {Sanders}, \citenamefont {Blais},\ and\ \citenamefont
  {Lalumi{\`e}re}}]{xue2008quantum}%
  \BibitemOpen
  \bibfield  {author} {\bibinfo {author} {\bibfnamefont {P.}~\bibnamefont
  {Xue}}, \bibinfo {author} {\bibfnamefont {B.~C.}\ \bibnamefont {Sanders}},
  \bibinfo {author} {\bibfnamefont {A.}~\bibnamefont {Blais}},\ and\ \bibinfo
  {author} {\bibfnamefont {K.}~\bibnamefont {Lalumi{\`e}re}},\ }\bibfield
  {title} {\bibinfo {title} {{Quantum walks on circles in phase space via
  superconducting circuit quantum electrodynamics}},\ }\href
  {https://doi.org/10.1103/PhysRevA.78.042334} {\bibfield  {journal} {\bibinfo
  {journal} {Phys. Rev. A}\ }\textbf {\bibinfo {volume} {78}},\ \bibinfo
  {pages} {042334} (\bibinfo {year} {2008})}\BibitemShut {NoStop}%
\bibitem [{\citenamefont {Schmitz}\ \emph {et~al.}(2009)\citenamefont
  {Schmitz}, \citenamefont {Matjeschk}, \citenamefont {Schneider},
  \citenamefont {Glueckert}, \citenamefont {Enderlein}, \citenamefont {Huber},\
  and\ \citenamefont {Schaetz}}]{schmitz2009quantum}%
  \BibitemOpen
  \bibfield  {author} {\bibinfo {author} {\bibfnamefont {H.}~\bibnamefont
  {Schmitz}}, \bibinfo {author} {\bibfnamefont {R.}~\bibnamefont {Matjeschk}},
  \bibinfo {author} {\bibfnamefont {C.}~\bibnamefont {Schneider}}, \bibinfo
  {author} {\bibfnamefont {J.}~\bibnamefont {Glueckert}}, \bibinfo {author}
  {\bibfnamefont {M.}~\bibnamefont {Enderlein}}, \bibinfo {author}
  {\bibfnamefont {T.}~\bibnamefont {Huber}},\ and\ \bibinfo {author}
  {\bibfnamefont {T.}~\bibnamefont {Schaetz}},\ }\bibfield  {title} {\bibinfo
  {title} {{Quantum Walk of a Trapped Ion in Phase Space}},\ }\href
  {https://doi.org/10.1103/PhysRevLett.103.090504} {\bibfield  {journal}
  {\bibinfo  {journal} {Phys. Rev. Lett.}\ }\textbf {\bibinfo {volume} {103}},\
  \bibinfo {pages} {090504} (\bibinfo {year} {2009})}\BibitemShut {NoStop}%
\bibitem [{\citenamefont {Flurin}\ \emph {et~al.}(2017)\citenamefont {Flurin},
  \citenamefont {Ramasesh}, \citenamefont {Hacohen-Gourgy}, \citenamefont
  {Martin}, \citenamefont {Yao},\ and\ \citenamefont
  {Siddiqi}}]{flurin2017observing}%
  \BibitemOpen
  \bibfield  {author} {\bibinfo {author} {\bibfnamefont {E.}~\bibnamefont
  {Flurin}}, \bibinfo {author} {\bibfnamefont {V.~V.}\ \bibnamefont
  {Ramasesh}}, \bibinfo {author} {\bibfnamefont {S.}~\bibnamefont
  {Hacohen-Gourgy}}, \bibinfo {author} {\bibfnamefont {L.~S.}\ \bibnamefont
  {Martin}}, \bibinfo {author} {\bibfnamefont {N.~Y.}\ \bibnamefont {Yao}},\
  and\ \bibinfo {author} {\bibfnamefont {I.}~\bibnamefont {Siddiqi}},\
  }\bibfield  {title} {\bibinfo {title} {{Observing Topological Invariants
  Using Quantum Walks in Superconducting Circuits}},\ }\href
  {https://doi.org/10.1103/PhysRevX.7.031023} {\bibfield  {journal} {\bibinfo
  {journal} {Phys. Rev. X}\ }\textbf {\bibinfo {volume} {7}},\ \bibinfo {pages}
  {031023} (\bibinfo {year} {2017})}\BibitemShut {NoStop}%
\bibitem [{\citenamefont {Marthaler}\ and\ \citenamefont
  {Dykman}(2007)}]{marthaler2007interference}%
  \BibitemOpen
  \bibfield  {author} {\bibinfo {author} {\bibfnamefont {M.}~\bibnamefont
  {Marthaler}}\ and\ \bibinfo {author} {\bibfnamefont {M.~I.}\ \bibnamefont
  {Dykman}},\ }\bibfield  {title} {\bibinfo {title} {Quantum interference in
  the classically forbidden region: {A} parametric oscillator},\ }\href
  {https://doi.org/10.1103/PhysRevA.76.010102} {\bibfield  {journal} {\bibinfo
  {journal} {Phys. Rev. A}\ }\textbf {\bibinfo {volume} {76}},\ \bibinfo
  {pages} {010102(R)} (\bibinfo {year} {2007})}\BibitemShut {NoStop}%
\bibitem [{\citenamefont {Goto}(2016)}]{Goto2016}%
  \BibitemOpen
  \bibfield  {author} {\bibinfo {author} {\bibfnamefont {H.}~\bibnamefont
  {Goto}},\ }\bibfield  {title} {\bibinfo {title} {Bifurcation-based adiabatic
  quantum computation with a nonlinear oscillator network},\ }\href
  {https://doi.org/10.1038/srep21686} {\bibfield  {journal} {\bibinfo
  {journal} {Sci. Rep.}\ }\textbf {\bibinfo {volume} {6}},\ \bibinfo {pages}
  {21686} (\bibinfo {year} {2016})}\BibitemShut {NoStop}%
\bibitem [{\citenamefont {Puri}\ \emph {et~al.}(2017)\citenamefont {Puri},
  \citenamefont {Boutin},\ and\ \citenamefont {Blais}}]{puri2017engineering}%
  \BibitemOpen
  \bibfield  {author} {\bibinfo {author} {\bibfnamefont {S.}~\bibnamefont
  {Puri}}, \bibinfo {author} {\bibfnamefont {S.}~\bibnamefont {Boutin}},\ and\
  \bibinfo {author} {\bibfnamefont {A.}~\bibnamefont {Blais}},\ }\bibfield
  {title} {\bibinfo {title} {Engineering the quantum states of light in a
  {K}err-nonlinear resonator by two-photon driving},\ }\href
  {https://doi.org/10.1038/s41534-017-0019-1} {\bibfield  {journal} {\bibinfo
  {journal} {npj Quantum Inf.}\ }\textbf {\bibinfo {volume} {3}},\ \bibinfo
  {pages} {18} (\bibinfo {year} {2017})}\BibitemShut {NoStop}%
\bibitem [{\citenamefont {Kwon}\ \emph {et~al.}(2022)\citenamefont {Kwon},
  \citenamefont {Watabe},\ and\ \citenamefont {Tsai}}]{kwon2022autonomous}%
  \BibitemOpen
  \bibfield  {author} {\bibinfo {author} {\bibfnamefont {S.}~\bibnamefont
  {Kwon}}, \bibinfo {author} {\bibfnamefont {S.}~\bibnamefont {Watabe}},\ and\
  \bibinfo {author} {\bibfnamefont {J.-S.}\ \bibnamefont {Tsai}},\ }\bibfield
  {title} {\bibinfo {title} {Autonomous quantum error correction in a
  four-photon {K}err parametric oscillator},\ }\href
  {https://doi.org/10.1038/s41534-022-00553-z} {\bibfield  {journal} {\bibinfo
  {journal} {npj Quantum Inf.}\ }\textbf {\bibinfo {volume} {8}},\ \bibinfo
  {pages} {40} (\bibinfo {year} {2022})}\BibitemShut {NoStop}%
\bibitem [{\citenamefont {Ch{\'a}vez-Carlos}\ \emph {et~al.}(2023)\citenamefont
  {Ch{\'a}vez-Carlos}, \citenamefont {Lezama}, \citenamefont {Corti{\~n}as},
  \citenamefont {Venkatraman}, \citenamefont {Devoret}, \citenamefont
  {Batista}, \citenamefont {P{\'e}rez-Bernal},\ and\ \citenamefont
  {Santos}}]{chavezcarlos2023kissing}%
  \BibitemOpen
  \bibfield  {author} {\bibinfo {author} {\bibfnamefont {J.}~\bibnamefont
  {Ch{\'a}vez-Carlos}}, \bibinfo {author} {\bibfnamefont {T.~L.~M.}\
  \bibnamefont {Lezama}}, \bibinfo {author} {\bibfnamefont {R.~G.}\
  \bibnamefont {Corti{\~n}as}}, \bibinfo {author} {\bibfnamefont
  {J.}~\bibnamefont {Venkatraman}}, \bibinfo {author} {\bibfnamefont {M.~H.}\
  \bibnamefont {Devoret}}, \bibinfo {author} {\bibfnamefont {V.~S.}\
  \bibnamefont {Batista}}, \bibinfo {author} {\bibfnamefont {F.}~\bibnamefont
  {P{\'e}rez-Bernal}},\ and\ \bibinfo {author} {\bibfnamefont {L.~F.}\
  \bibnamefont {Santos}},\ }\bibfield  {title} {\bibinfo {title} {Spectral
  kissing and its dynamical consequences in the squeeze-driven {K}err
  oscillator},\ }\href {https://doi.org/10.1038/s41534-023-00745-1} {\bibfield
  {journal} {\bibinfo  {journal} {npj Quantum Inf.}\ }\textbf {\bibinfo
  {volume} {9}},\ \bibinfo {pages} {76} (\bibinfo {year} {2023})}\BibitemShut
  {NoStop}%
\bibitem [{\citenamefont {Reynoso}\ \emph {et~al.}(2023)\citenamefont
  {Reynoso}, \citenamefont {Nader}, \citenamefont {Ch{\'a}vez-Carlos},
  \citenamefont {Ordaz-Mendoza}, \citenamefont {Corti{\~n}as}, \citenamefont
  {Batista}, \citenamefont {Lerma-Hern{\'a}ndez}, \citenamefont
  {P{\'e}rez-Bernal},\ and\ \citenamefont
  {Santos}}]{pradoreynoso2023tunneling}%
  \BibitemOpen
  \bibfield  {author} {\bibinfo {author} {\bibfnamefont {M.~A.~P.}\
  \bibnamefont {Reynoso}}, \bibinfo {author} {\bibfnamefont {D.~J.}\
  \bibnamefont {Nader}}, \bibinfo {author} {\bibfnamefont {J.}~\bibnamefont
  {Ch{\'a}vez-Carlos}}, \bibinfo {author} {\bibfnamefont {B.~E.}\ \bibnamefont
  {Ordaz-Mendoza}}, \bibinfo {author} {\bibfnamefont {R.~G.}\ \bibnamefont
  {Corti{\~n}as}}, \bibinfo {author} {\bibfnamefont {V.~S.}\ \bibnamefont
  {Batista}}, \bibinfo {author} {\bibfnamefont {S.}~\bibnamefont
  {Lerma-Hern{\'a}ndez}}, \bibinfo {author} {\bibfnamefont {F.}~\bibnamefont
  {P{\'e}rez-Bernal}},\ and\ \bibinfo {author} {\bibfnamefont {L.~F.}\
  \bibnamefont {Santos}},\ }\bibfield  {title} {\bibinfo {title} {Quantum
  tunneling and level crossings in the squeeze-driven {K}err oscillator},\
  }\href {https://doi.org/10.1103/PhysRevA.108.033709} {\bibfield  {journal}
  {\bibinfo  {journal} {Phys. Rev. A}\ }\textbf {\bibinfo {volume} {108}},\
  \bibinfo {pages} {033709} (\bibinfo {year} {2023})}\BibitemShut {NoStop}%
\bibitem [{\citenamefont {Iachello}\ \emph {et~al.}(2023)\citenamefont
  {Iachello}, \citenamefont {Cortiñas}, \citenamefont {Pérez-Bernal},\ and\
  \citenamefont {Santos}}]{iachello2023symmetries}%
  \BibitemOpen
  \bibfield  {author} {\bibinfo {author} {\bibfnamefont {F.}~\bibnamefont
  {Iachello}}, \bibinfo {author} {\bibfnamefont {R.~G.}\ \bibnamefont
  {Cortiñas}}, \bibinfo {author} {\bibfnamefont {F.}~\bibnamefont
  {Pérez-Bernal}},\ and\ \bibinfo {author} {\bibfnamefont {L.~F.}\
  \bibnamefont {Santos}},\ }\bibfield  {title} {\bibinfo {title} {Symmetries of
  the squeeze-driven {K}err oscillator},\ }\href
  {https://doi.org/10.1088/1751-8121/ad09eb} {\bibfield  {journal} {\bibinfo
  {journal} {Journal of Physics A: Mathematical and Theoretical}\ }\textbf
  {\bibinfo {volume} {56}},\ \bibinfo {pages} {495305} (\bibinfo {year}
  {2023})}\BibitemShut {NoStop}%
\bibitem [{\citenamefont {Ruiz}\ \emph {et~al.}(2023)\citenamefont {Ruiz},
  \citenamefont {Gautier}, \citenamefont {Guillaud},\ and\ \citenamefont
  {Mirrahimi}}]{ruiz2023twophoton}%
  \BibitemOpen
  \bibfield  {author} {\bibinfo {author} {\bibfnamefont {D.}~\bibnamefont
  {Ruiz}}, \bibinfo {author} {\bibfnamefont {R.}~\bibnamefont {Gautier}},
  \bibinfo {author} {\bibfnamefont {J.}~\bibnamefont {Guillaud}},\ and\
  \bibinfo {author} {\bibfnamefont {M.}~\bibnamefont {Mirrahimi}},\ }\bibfield
  {title} {\bibinfo {title} {Two-photon driven {K}err quantum oscillator with
  multiple spectral degeneracies},\ }\href
  {https://doi.org/10.1103/PhysRevA.107.042407} {\bibfield  {journal} {\bibinfo
   {journal} {Phys. Rev. A}\ }\textbf {\bibinfo {volume} {107}},\ \bibinfo
  {pages} {042407} (\bibinfo {year} {2023})}\BibitemShut {NoStop}%
\bibitem [{\citenamefont {Frattini}\ \emph {et~al.}(2024)\citenamefont
  {Frattini}, \citenamefont {Corti{\~n}as}, \citenamefont {Venkatraman},
  \citenamefont {Xiao}, \citenamefont {Su}, \citenamefont {Lei}, \citenamefont
  {Chapman}, \citenamefont {Joshi}, \citenamefont {Girvin}, \citenamefont
  {Schoelkopf}, \citenamefont {Puri},\ and\ \citenamefont
  {Devoret}}]{frattini2024pairwise}%
  \BibitemOpen
  \bibfield  {author} {\bibinfo {author} {\bibfnamefont {N.~E.}\ \bibnamefont
  {Frattini}}, \bibinfo {author} {\bibfnamefont {R.~G.}\ \bibnamefont
  {Corti{\~n}as}}, \bibinfo {author} {\bibfnamefont {J.}~\bibnamefont
  {Venkatraman}}, \bibinfo {author} {\bibfnamefont {X.}~\bibnamefont {Xiao}},
  \bibinfo {author} {\bibfnamefont {Q.}~\bibnamefont {Su}}, \bibinfo {author}
  {\bibfnamefont {C.~U.}\ \bibnamefont {Lei}}, \bibinfo {author} {\bibfnamefont
  {B.~J.}\ \bibnamefont {Chapman}}, \bibinfo {author} {\bibfnamefont {V.~R.}\
  \bibnamefont {Joshi}}, \bibinfo {author} {\bibfnamefont {S.~M.}\ \bibnamefont
  {Girvin}}, \bibinfo {author} {\bibfnamefont {R.~J.}\ \bibnamefont
  {Schoelkopf}}, \bibinfo {author} {\bibfnamefont {S.}~\bibnamefont {Puri}},\
  and\ \bibinfo {author} {\bibfnamefont {M.~H.}\ \bibnamefont {Devoret}},\
  }\bibfield  {title} {\bibinfo {title} {Observation of pairwise level
  degeneracies and the quantum regime of the {A}rrhenius law in a double-well
  parametric oscillator},\ }\href {https://doi.org/10.1103/PhysRevX.14.031040}
  {\bibfield  {journal} {\bibinfo  {journal} {Phys. Rev. X}\ }\textbf {\bibinfo
  {volume} {14}},\ \bibinfo {pages} {031040} (\bibinfo {year}
  {2024})}\BibitemShut {NoStop}%
\bibitem [{\citenamefont {Venkatraman}\ \emph {et~al.}(2024)\citenamefont
  {Venkatraman}, \citenamefont {Corti{\~n}as}, \citenamefont {Frattini},
  \citenamefont {Xiao},\ and\ \citenamefont
  {Devoret}}]{venkatraman2024degeneracies}%
  \BibitemOpen
  \bibfield  {author} {\bibinfo {author} {\bibfnamefont {J.}~\bibnamefont
  {Venkatraman}}, \bibinfo {author} {\bibfnamefont {R.~G.}\ \bibnamefont
  {Corti{\~n}as}}, \bibinfo {author} {\bibfnamefont {N.~E.}\ \bibnamefont
  {Frattini}}, \bibinfo {author} {\bibfnamefont {X.}~\bibnamefont {Xiao}},\
  and\ \bibinfo {author} {\bibfnamefont {M.~H.}\ \bibnamefont {Devoret}},\
  }\bibfield  {title} {\bibinfo {title} {A driven {K}err oscillator with
  two-fold degeneracies for qubit protection},\ }\href
  {https://doi.org/10.1073/pnas.2311241121} {\bibfield  {journal} {\bibinfo
  {journal} {Proc. Natl. Acad. Sci. U.S.A.}\ }\textbf {\bibinfo {volume}
  {121}},\ \bibinfo {pages} {e2311241121} (\bibinfo {year} {2024})}\BibitemShut
  {NoStop}%
\bibitem [{\citenamefont {Reynoso}\ \emph {et~al.}(2025)\citenamefont
  {Reynoso}, \citenamefont {Signor}, \citenamefont {Khalouf-Rivera},
  \citenamefont {Ribeiro}, \citenamefont {P{\'e}rez-Bernal},\ and\
  \citenamefont {Santos}}]{pradoreynoso2025phase}%
  \BibitemOpen
  \bibfield  {author} {\bibinfo {author} {\bibfnamefont {M.~A.~P.}\
  \bibnamefont {Reynoso}}, \bibinfo {author} {\bibfnamefont {E.~M.}\
  \bibnamefont {Signor}}, \bibinfo {author} {\bibfnamefont {J.}~\bibnamefont
  {Khalouf-Rivera}}, \bibinfo {author} {\bibfnamefont {A.~D.}\ \bibnamefont
  {Ribeiro}}, \bibinfo {author} {\bibfnamefont {F.}~\bibnamefont
  {P{\'e}rez-Bernal}},\ and\ \bibinfo {author} {\bibfnamefont {L.~F.}\
  \bibnamefont {Santos}},\ }\bibfield  {title} {\bibinfo {title} {Phase
  transitions, symmetries, and tunneling in {K}err parametric oscillators},\
  }\href {https://doi.org/10.1103/6vj6-v7yh} {\bibfield  {journal} {\bibinfo
  {journal} {Phys. Rev. A}\ }\textbf {\bibinfo {volume} {112}},\ \bibinfo
  {pages} {032415} (\bibinfo {year} {2025})}\BibitemShut {NoStop}%
\bibitem [{\citenamefont {Guo}\ \emph {et~al.}(2013)\citenamefont {Guo},
  \citenamefont {Marthaler},\ and\ \citenamefont
  {Sch{\"o}n}}]{guo2013phasespace}%
  \BibitemOpen
  \bibfield  {author} {\bibinfo {author} {\bibfnamefont {L.}~\bibnamefont
  {Guo}}, \bibinfo {author} {\bibfnamefont {M.}~\bibnamefont {Marthaler}},\
  and\ \bibinfo {author} {\bibfnamefont {G.}~\bibnamefont {Sch{\"o}n}},\
  }\bibfield  {title} {\bibinfo {title} {Phase space crystals: {A} new way to
  create a quasienergy band structure},\ }\href
  {https://doi.org/10.1103/PhysRevLett.111.205303} {\bibfield  {journal}
  {\bibinfo  {journal} {Phys. Rev. Lett.}\ }\textbf {\bibinfo {volume} {111}},\
  \bibinfo {pages} {205303} (\bibinfo {year} {2013})}\BibitemShut {NoStop}%
\bibitem [{\citenamefont {Guo}\ and\ \citenamefont
  {Marthaler}(2016)}]{guo2016synthesizing}%
  \BibitemOpen
  \bibfield  {author} {\bibinfo {author} {\bibfnamefont {L.}~\bibnamefont
  {Guo}}\ and\ \bibinfo {author} {\bibfnamefont {M.}~\bibnamefont
  {Marthaler}},\ }\bibfield  {title} {\bibinfo {title} {Synthesizing lattice
  structures in phase space},\ }\href
  {https://doi.org/10.1088/1367-2630/18/2/023006} {\bibfield  {journal}
  {\bibinfo  {journal} {New J. Phys.}\ }\textbf {\bibinfo {volume} {18}},\
  \bibinfo {pages} {023006} (\bibinfo {year} {2016})}\BibitemShut {NoStop}%
\bibitem [{\citenamefont {Zhang}\ \emph {et~al.}(2017)\citenamefont {Zhang},
  \citenamefont {Gosner}, \citenamefont {Girvin}, \citenamefont {Ankerhold},\
  and\ \citenamefont {Dykman}}]{zhang2017timetranslation}%
  \BibitemOpen
  \bibfield  {author} {\bibinfo {author} {\bibfnamefont {Y.}~\bibnamefont
  {Zhang}}, \bibinfo {author} {\bibfnamefont {J.}~\bibnamefont {Gosner}},
  \bibinfo {author} {\bibfnamefont {S.~M.}\ \bibnamefont {Girvin}}, \bibinfo
  {author} {\bibfnamefont {J.}~\bibnamefont {Ankerhold}},\ and\ \bibinfo
  {author} {\bibfnamefont {M.~I.}\ \bibnamefont {Dykman}},\ }\bibfield  {title}
  {\bibinfo {title} {Time-translation-symmetry breaking in a driven oscillator:
  {F}rom the quantum coherent to the incoherent regime},\ }\href
  {https://doi.org/10.1103/PhysRevA.96.052124} {\bibfield  {journal} {\bibinfo
  {journal} {Phys. Rev. A}\ }\textbf {\bibinfo {volume} {96}},\ \bibinfo
  {pages} {052124} (\bibinfo {year} {2017})}\BibitemShut {NoStop}%
\bibitem [{\citenamefont {L{\"o}rch}\ \emph {et~al.}(2019)\citenamefont
  {L{\"o}rch}, \citenamefont {Zhang}, \citenamefont {Bruder},\ and\
  \citenamefont {Dykman}}]{lorch2019periodtripling}%
  \BibitemOpen
  \bibfield  {author} {\bibinfo {author} {\bibfnamefont {N.}~\bibnamefont
  {L{\"o}rch}}, \bibinfo {author} {\bibfnamefont {Y.}~\bibnamefont {Zhang}},
  \bibinfo {author} {\bibfnamefont {C.}~\bibnamefont {Bruder}},\ and\ \bibinfo
  {author} {\bibfnamefont {M.~I.}\ \bibnamefont {Dykman}},\ }\bibfield  {title}
  {\bibinfo {title} {Quantum state preparation for coupled period tripling
  oscillators},\ }\href {https://doi.org/10.1103/PhysRevResearch.1.023023}
  {\bibfield  {journal} {\bibinfo  {journal} {Phys. Rev. Res.}\ }\textbf
  {\bibinfo {volume} {1}},\ \bibinfo {pages} {023023} (\bibinfo {year}
  {2019})}\BibitemShut {NoStop}%
\bibitem [{\citenamefont {Bruno}\ \emph {et~al.}(2026)\citenamefont {Bruno},
  \citenamefont {Potts}, \citenamefont {Grimm},\ and\ \citenamefont
  {Brunelli}}]{bruno2026threephoton}%
  \BibitemOpen
  \bibfield  {author} {\bibinfo {author} {\bibfnamefont {A.}~\bibnamefont
  {Bruno}}, \bibinfo {author} {\bibfnamefont {P.~P.}\ \bibnamefont {Potts}},
  \bibinfo {author} {\bibfnamefont {A.}~\bibnamefont {Grimm}},\ and\ \bibinfo
  {author} {\bibfnamefont {M.}~\bibnamefont {Brunelli}},\ }\href
  {https://arxiv.org/abs/2605.21036} {\bibinfo {title} {Quantum theory of a
  three-photon {Kerr} parametric oscillator: from exact solution to the
  {Kerr}-cat qutrit}} (\bibinfo {year} {2026}),\ \Eprint
  {https://arxiv.org/abs/2605.21036} {arXiv:2605.21036 [quant-ph]} \BibitemShut
  {NoStop}%
\bibitem [{\citenamefont {Arndt}\ and\ \citenamefont
  {Hassler}(2022)}]{arndt2022prl}%
  \BibitemOpen
  \bibfield  {author} {\bibinfo {author} {\bibfnamefont {L.}~\bibnamefont
  {Arndt}}\ and\ \bibinfo {author} {\bibfnamefont {F.}~\bibnamefont
  {Hassler}},\ }\bibfield  {title} {\bibinfo {title} {Period tripling due to
  parametric down-conversion in circuit {QED}},\ }\href
  {https://doi.org/10.1103/PhysRevLett.128.187701} {\bibfield  {journal}
  {\bibinfo  {journal} {Phys. Rev. Lett.}\ }\textbf {\bibinfo {volume} {128}},\
  \bibinfo {pages} {187701} (\bibinfo {year} {2022})}\BibitemShut {NoStop}%
\bibitem [{\citenamefont {Svensson}\ \emph {et~al.}(2017)\citenamefont
  {Svensson}, \citenamefont {Bengtsson}, \citenamefont {Krantz}, \citenamefont
  {Bylander}, \citenamefont {Shumeiko},\ and\ \citenamefont
  {Delsing}}]{svensson2017periodtripling}%
  \BibitemOpen
  \bibfield  {author} {\bibinfo {author} {\bibfnamefont {I.-M.}\ \bibnamefont
  {Svensson}}, \bibinfo {author} {\bibfnamefont {A.}~\bibnamefont {Bengtsson}},
  \bibinfo {author} {\bibfnamefont {P.}~\bibnamefont {Krantz}}, \bibinfo
  {author} {\bibfnamefont {J.}~\bibnamefont {Bylander}}, \bibinfo {author}
  {\bibfnamefont {V.}~\bibnamefont {Shumeiko}},\ and\ \bibinfo {author}
  {\bibfnamefont {P.}~\bibnamefont {Delsing}},\ }\bibfield  {title} {\bibinfo
  {title} {Period-tripling subharmonic oscillations in a driven superconducting
  resonator},\ }\href {https://doi.org/10.1103/PhysRevB.96.174503} {\bibfield
  {journal} {\bibinfo  {journal} {Phys. Rev. B}\ }\textbf {\bibinfo {volume}
  {96}},\ \bibinfo {pages} {174503} (\bibinfo {year} {2017})}\BibitemShut
  {NoStop}%
\bibitem [{\citenamefont {Kwon}\ \emph {et~al.}(2026)\citenamefont {Kwon},
  \citenamefont {Hoshi}, \citenamefont {Nagase}, \citenamefont {Sugiyama},
  \citenamefont {Mukai}, \citenamefont {Takemura}, \citenamefont {Kojima},
  \citenamefont {Zhou}, \citenamefont {Watabe}, \citenamefont {Yoshihara},\
  and\ \citenamefont {Tsai}}]{kwon2026catqutrit}%
  \BibitemOpen
  \bibfield  {author} {\bibinfo {author} {\bibfnamefont {S.}~\bibnamefont
  {Kwon}}, \bibinfo {author} {\bibfnamefont {D.}~\bibnamefont {Hoshi}},
  \bibinfo {author} {\bibfnamefont {T.}~\bibnamefont {Nagase}}, \bibinfo
  {author} {\bibfnamefont {D.}~\bibnamefont {Sugiyama}}, \bibinfo {author}
  {\bibfnamefont {H.}~\bibnamefont {Mukai}}, \bibinfo {author} {\bibfnamefont
  {K.}~\bibnamefont {Takemura}}, \bibinfo {author} {\bibfnamefont
  {R.}~\bibnamefont {Kojima}}, \bibinfo {author} {\bibfnamefont
  {Y.}~\bibnamefont {Zhou}}, \bibinfo {author} {\bibfnamefont {S.}~\bibnamefont
  {Watabe}}, \bibinfo {author} {\bibfnamefont {F.}~\bibnamefont {Yoshihara}},\
  and\ \bibinfo {author} {\bibfnamefont {J.-S.}\ \bibnamefont {Tsai}},\
  }\bibfield  {title} {\bibinfo {title} {Realisation of a protected cat-qutrit
  manifold via engineered quantum tunnelling},\ }\href
  {https://doi.org/10.1038/s41467-026-78631-5} {\bibfield  {journal} {\bibinfo
  {journal} {Nat. Commun.}\ }\textbf {\bibinfo {volume} {17}},\ \bibinfo
  {pages} {11736} (\bibinfo {year} {2026})}\BibitemShut {NoStop}%
\bibitem [{\citenamefont {Zhang}\ and\ \citenamefont
  {Dykman}(2019)}]{zhang2019nonlocal}%
  \BibitemOpen
  \bibfield  {author} {\bibinfo {author} {\bibfnamefont {Y.}~\bibnamefont
  {Zhang}}\ and\ \bibinfo {author} {\bibfnamefont {M.~I.}\ \bibnamefont
  {Dykman}},\ }\bibfield  {title} {\bibinfo {title} {Nonlocal random walk over
  {F}loquet states of a dissipative nonlinear oscillator},\ }\href
  {https://doi.org/10.1103/PhysRevE.100.052148} {\bibfield  {journal} {\bibinfo
   {journal} {Phys. Rev. E}\ }\textbf {\bibinfo {volume} {100}},\ \bibinfo
  {pages} {052148} (\bibinfo {year} {2019})}\BibitemShut {NoStop}%
\bibitem [{\citenamefont {Gosner}\ \emph {et~al.}(2020)\citenamefont {Gosner},
  \citenamefont {Kubala},\ and\ \citenamefont
  {Ankerhold}}]{gosner2020periodtripling}%
  \BibitemOpen
  \bibfield  {author} {\bibinfo {author} {\bibfnamefont {J.}~\bibnamefont
  {Gosner}}, \bibinfo {author} {\bibfnamefont {B.}~\bibnamefont {Kubala}},\
  and\ \bibinfo {author} {\bibfnamefont {J.}~\bibnamefont {Ankerhold}},\
  }\bibfield  {title} {\bibinfo {title} {Relaxation dynamics and dissipative
  phase transition in quantum oscillators with period tripling},\ }\href
  {https://doi.org/10.1103/PhysRevB.101.054501} {\bibfield  {journal} {\bibinfo
   {journal} {Phys. Rev. B}\ }\textbf {\bibinfo {volume} {101}},\ \bibinfo
  {pages} {054501} (\bibinfo {year} {2020})}\BibitemShut {NoStop}%
\bibitem [{\citenamefont {Iyama}\ \emph {et~al.}(2024)\citenamefont {Iyama},
  \citenamefont {Kamiya}, \citenamefont {Fujii}, \citenamefont {Mukai},
  \citenamefont {Zhou}, \citenamefont {Nagase}, \citenamefont {Tomonaga},
  \citenamefont {Wang}, \citenamefont {Xue}, \citenamefont {Watabe},
  \citenamefont {Kwon},\ and\ \citenamefont {Tsai}}]{iyama2024interference}%
  \BibitemOpen
  \bibfield  {author} {\bibinfo {author} {\bibfnamefont {D.}~\bibnamefont
  {Iyama}}, \bibinfo {author} {\bibfnamefont {T.}~\bibnamefont {Kamiya}},
  \bibinfo {author} {\bibfnamefont {S.}~\bibnamefont {Fujii}}, \bibinfo
  {author} {\bibfnamefont {H.}~\bibnamefont {Mukai}}, \bibinfo {author}
  {\bibfnamefont {Y.}~\bibnamefont {Zhou}}, \bibinfo {author} {\bibfnamefont
  {T.}~\bibnamefont {Nagase}}, \bibinfo {author} {\bibfnamefont
  {A.}~\bibnamefont {Tomonaga}}, \bibinfo {author} {\bibfnamefont
  {R.}~\bibnamefont {Wang}}, \bibinfo {author} {\bibfnamefont {J.-J.}\
  \bibnamefont {Xue}}, \bibinfo {author} {\bibfnamefont {S.}~\bibnamefont
  {Watabe}}, \bibinfo {author} {\bibfnamefont {S.}~\bibnamefont {Kwon}},\ and\
  \bibinfo {author} {\bibfnamefont {J.-S.}\ \bibnamefont {Tsai}},\ }\bibfield
  {title} {\bibinfo {title} {Observation and manipulation of quantum
  interference in a superconducting {K}err parametric oscillator},\ }\href
  {https://doi.org/10.1038/s41467-023-44496-1} {\bibfield  {journal} {\bibinfo
  {journal} {Nat. Commun.}\ }\textbf {\bibinfo {volume} {15}},\ \bibinfo
  {pages} {86} (\bibinfo {year} {2024})}\BibitemShut {NoStop}%
\bibitem [{Bid()}]{BidhiPreparation}%
  \BibitemOpen
  \href@noop {} {}\bibinfo {note} {We are preparing a manuscript on level
  crossings in multiphoton Kerr parametric oscillators}\BibitemShut {NoStop}%
\bibitem [{\citenamefont {Jain}\ and\ \citenamefont
  {Kivelson}(1988)}]{jain1988model}%
  \BibitemOpen
  \bibfield  {author} {\bibinfo {author} {\bibfnamefont {J.~K.}\ \bibnamefont
  {Jain}}\ and\ \bibinfo {author} {\bibfnamefont {S.}~\bibnamefont
  {Kivelson}},\ }\bibfield  {title} {\bibinfo {title} {Model tunneling problems
  in a high magnetic field},\ }\href {https://doi.org/10.1103/PhysRevB.37.4111}
  {\bibfield  {journal} {\bibinfo  {journal} {Phys. Rev. B}\ }\textbf {\bibinfo
  {volume} {37}},\ \bibinfo {pages} {4111} (\bibinfo {year}
  {1988})}\BibitemShut {NoStop}%
\bibitem [{\citenamefont {Zhao}\ \emph {et~al.}(2026)\citenamefont {Zhao},
  \citenamefont {Chou},\ and\ \citenamefont {Das~Sarma}}]{zhao2026magnetic}%
  \BibitemOpen
  \bibfield  {author} {\bibinfo {author} {\bibfnamefont {J.-Y.}\ \bibnamefont
  {Zhao}}, \bibinfo {author} {\bibfnamefont {Y.-Z.}\ \bibnamefont {Chou}},\
  and\ \bibinfo {author} {\bibfnamefont {S.}~\bibnamefont {Das~Sarma}},\
  }\href@noop {} {\bibinfo {title} {Magnetic breakdown and anomalous quantum
  oscillation in rhombohedral tetralayer graphene}} (\bibinfo {year} {2026}),\
  \Eprint {https://arxiv.org/abs/2607.27207} {arXiv:2607.27207
  [cond-mat.mes-hall]} \BibitemShut {NoStop}%
\bibitem [{\citenamefont {Abad}\ \emph {et~al.}(2022)\citenamefont {Abad},
  \citenamefont {Fern{\'a}ndez-Pend{\'a}s}, \citenamefont {Frisk~Kockum},\ and\
  \citenamefont {Johansson}}]{abad2022universal}%
  \BibitemOpen
  \bibfield  {author} {\bibinfo {author} {\bibfnamefont {T.}~\bibnamefont
  {Abad}}, \bibinfo {author} {\bibfnamefont {J.}~\bibnamefont
  {Fern{\'a}ndez-Pend{\'a}s}}, \bibinfo {author} {\bibfnamefont
  {A.}~\bibnamefont {Frisk~Kockum}},\ and\ \bibinfo {author} {\bibfnamefont
  {G.}~\bibnamefont {Johansson}},\ }\bibfield  {title} {\bibinfo {title}
  {Universal fidelity reduction of quantum operations from weak dissipation},\
  }\href {https://doi.org/10.1103/PhysRevLett.129.150504} {\bibfield  {journal}
  {\bibinfo  {journal} {Phys. Rev. Lett.}\ }\textbf {\bibinfo {volume} {129}},\
  \bibinfo {pages} {150504} (\bibinfo {year} {2022})}\BibitemShut {NoStop}%
\end{thebibliography}
\end{document}